\documentclass[a4paper, amsfonts, amssymb, amsmath, reprint, nofootinbib, twoside, floatfix]{revtex4-1}
\usepackage[english]{babel}
\usepackage[utf8]{inputenc}
\usepackage{amsthm}
\usepackage{mathtools}
\usepackage{physics}
\usepackage{xcolor}
\usepackage{graphicx}
\graphicspath{{fig/}}
\usepackage[left=13.5mm,right=13.5mm,top=35mm,columnsep=15pt]{geometry} %
\usepackage{adjustbox}
\usepackage{float}
\usepackage{placeins}
\usepackage[T1]{fontenc}
\usepackage{csquotes}

\newcommand{\ArchitectureTrialsPerSubject}{3600}
\newcommand{\EEGTimingAnonymousSessions}{108}
\newcommand{\EEGTimingEpochsPerSession}{300}
\newcommand{\EEGTimingShortenedEpochRestSamples}{8}
\newcommand{\EEGTimingShortenedSessions}{3}
\newcommand{\EEGTimingShortenedStimulusDuration}{1.967}
\newcommand{\NIRxLongChannels}{22}
\newcommand{\NIRxCorticalOccipitalChannels}{20}
\newcommand{\NIRxCerebellarChannelsWord}{two}
\newcommand{\NIRxAALRadiusMM}{10}
\newcommand{\ArchitectureParamsEEGNet}{28,042}
\newcommand{\ArchitectureParamsMIL}{226,972}
\newcommand{\ArchitectureParamsMultiScale}{144,506}
\newcommand{\ArchitectureSeedMeanDeltaRangePP}{7.4--7.9}
\newcommand{\ArchitectureSmallestSeedDeltaPP}{5.6}
\newcommand{\EEGCapEEGNetRan}{212}
\newcommand{\EEGCapMultiScaleRan}{213}
\newcommand{\EEGCausalOnsetRange}{270--310~ms}
\newcommand{\EEGEarlyWindowRange}{9.6--10.1\%}
\newcommand{\EEGLearningControlMaxAbsPP}{1.6}
\newcommand{\EEGLearningNewSlope}{3.0 percentage points}
\newcommand{\EEGLearningPeopleMinusSessionsCount}{seven of the eight}
\newcommand{\EEGLearningSessionsSlope}{1.6 percentage points}
\newcommand{\EEGLearningWithinFromThreeSlopePP}{8.8}
\newcommand{\EEGLearningWithinFromTwoSlopePP}{10.3}
\newcommand{\EEGLearningWithinOne}{39.1\%}
\newcommand{\EEGLearningWithinSlope}{9.4 percentage points}
\newcommand{\EEGLearningWithinSlopeCI}{7.3--11.7}
\newcommand{\EEGLearningWithinTen}{67.9\%}
\newcommand{\EEGLinearBaselineAccuracy}{40.1\%}
\newcommand{\EEGMainAccuracy}{67.6\%}
\newcommand{\EEGMainAccuracyRange}{40.6--88.5\%}
\newcommand{\EEGMapNetworkR}{0.94}
\newcommand{\EEGMapTopLossesPP}{14.0, 10.2 and 10.0}
\newcommand{\EEGPatternBetweenR}{0.27}
\newcommand{\EEGPatternBetweenRRange}{0.17 to 0.44}
\newcommand{\EEGPatternPeakRange}{330 to 350~ms}
\newcommand{\EEGPatternPeakSeven}{470~ms}
\newcommand{\EEGPatternSplitHalfLowPair}{0.17 and 0.15}
\newcommand{\EEGPatternSplitHalfSixRange}{0.62 to 0.84}
\newcommand{\EEGPatternTransferLevelsP}{=0.0008}
\newcommand{\EEGPatternTransferLevelsR}{0.65}
\newcommand{\EEGPatternTransferP}{=0.037}
\newcommand{\EEGPatternTransferR}{0.51}
\newcommand{\EEGPoolOneMean}{55.1\%}
\newcommand{\EEGPoolTenMean}{82.3\%}
\newcommand{\EEGPseudoCausalOnset}{305~ms}
\newcommand{\EEGPseudoPeakRange}{405--415~ms}
\newcommand{\EEGPseudoZeroPhaseOnsetRange}{165--185~ms}
\newcommand{\EEGRawOnsetRange}{250--310~ms}
\newcommand{\EEGTransferOwnP}{0.008}
\newcommand{\EEGVariantHybridAccuracy}{65.8\%}
\newcommand{\EEGVariantNetworkGainMILPP}{5.3}
\newcommand{\EEGVariantTrainingGainDecoderPP}{2.5}
\newcommand{\EEGZeroPhaseOnsetRange}{130--270~ms}
\newcommand{\MILArchCIHighPP}{8.6}
\newcommand{\MILArchCILowPP}{6.6}
\newcommand{\MILArchMeanDeltaPP}{7.6}
\newcommand{\MILArchSignFlipP}{0.03125}
\newcommand{\MILArchWithoutTuningPP}{7.2}
\newcommand{\MILSequenceRepeatedSevenAccuracy}{80.6\%}
\newcommand{\MILSequenceRepeatedTwelveAccuracy}{88.7\%}
\newcommand{\MILSequenceSpecificSevenAccuracy}{84.1\%}
\newcommand{\MILSequenceSpecificTwelveAccuracy}{87.8\%}
\newcommand{\NIRxBackgroundBinaryMean}{55.2\%}
\newcommand{\NIRxBackgroundOtherSplitsMean}{57.7\%}
\newcommand{\NIRxBackgroundRank}{105}
\newcommand{\NIRxBiasNullExceedMaxP}{0.033}
\newcommand{\NIRxBinomialThreshold}{11.2\%}
\newcommand{\NIRxChanceSubjectFiveP}{0.28}
\newcommand{\NIRxChanceSubjectSevenP}{0.03125}
\newcommand{\NIRxClassPeakRange}{5.5--6.5~s}
\newcommand{\NIRxCouplingNearChance}{0.91 and 0.96}
\newcommand{\NIRxCouplingOthersRange}{0.85--1.00}
\newcommand{\NIRxCrossPairMean}{13.1\%}
\newcommand{\NIRxCrossPooledTopRange}{14.8--20.2\%}
\newcommand{\NIRxCurrentBinZeroTwoRange}{8.9--12.4\%}
\newcommand{\NIRxFusionCohortP}{0.09}
\newcommand{\NIRxFusionGainRange}{$-$0.9 to $+$5.5}
\newcommand{\NIRxFusionSubjectThreeWorstSessionPP}{14.7}
\newcommand{\NIRxFusionTopFiveMeanGainPP}{2.91}
\newcommand{\NIRxFusionTopFiveP}{0.125}
\newcommand{\NIRxFusionValAlphaMeanGainPP}{2.0}
\newcommand{\NIRxLSAAdjacentR}{0.43}
\newcommand{\NIRxLSAConditionRange}{368--402}
\newcommand{\NIRxLSAVIFMedian}{9.2}
\newcommand{\NIRxLSAWindowEightMaxAbsPP}{13.2}
\newcommand{\NIRxLearningCrossOne}{13.2\%}
\newcommand{\NIRxLearningCrossSix}{16.4\%}
\newcommand{\NIRxLearningWithinFour}{24.7\%}
\newcommand{\NIRxLearningWithinOne}{22.4\%}
\newcommand{\NIRxMBLLHbOMinR}{0.98}
\newcommand{\NIRxMBLLHbRMedianRange}{0.69--0.97}
\newcommand{\NIRxMapMaxLossTopRange}{3.7 to 10.1}
\newcommand{\NIRxMapSplitHalfNearChance}{0.04 and $-$0.19}
\newcommand{\NIRxMapSplitHalfTopRange}{0.56 to 0.88}
\newcommand{\NIRxMapTransferLevelsP}{=0.006}
\newcommand{\NIRxMapTransferLevelsR}{0.62}
\newcommand{\NIRxMapTransferTopFiveLevelsP}{=0.121}
\newcommand{\NIRxNoiseNearChance}{553 and 523~nM}
\newcommand{\NIRxNoiseOthersRange}{154--280~nM}
\newcommand{\NIRxPoolGainP}{0.016}
\newcommand{\NIRxPoolNearChanceMax}{15.1\%}
\newcommand{\NIRxPoolOneMean}{24.7\%}
\newcommand{\NIRxPoolTenAverageMean}{47.9\%}
\newcommand{\NIRxPoolTenBest}{88.1\%}
\newcommand{\NIRxPoolTenMean}{48.3\%}
\newcommand{\NIRxPoolTenRange}{12.8--88.1\%}
\newcommand{\NIRxPreviousBinZeroTwoMax}{28.9\%}
\newcommand{\NIRxPrimaryAboveChanceRange}{17.7--40.9\%}
\newcommand{\NIRxRidgeCPointOneFolds}{31 of the 42 folds}
\newcommand{\NIRxRidgeMidPenaltyFolds}{23 of the 42 folds}
\newcommand{\NIRxRidgeNearestShortOthersMaxAbsPP}{1.3}
\newcommand{\NIRxRidgeNearestShortSubjectOnePP}{3.9}
\newcommand{\NIRxRidgePeakSixFolds}{13 of the 42 folds}
\newcommand{\NIRxShortOnlyRange}{8.7--10.6\%}
\newcommand{\NIRxShuffledRange}{9.7--11.0\%}
\newcommand{\NIRxTenVersusEEGOneP}{0.34}
\newcommand{\NIRxUnregLSAWindowEightMaxAbsPP}{2.5}
\newcommand{\NIRxValAlphaRange}{0.25--1.00}
\newcommand{\NIRxVersusEEGOneP}{0.016}
\newcommand{\NIRxWindowEightSubjectEight}{14.1\%}
\usepackage[pdftex, hidelinks, pdftitle={Decoding image categories with low-density EEG and fNIRS}, pdfauthor={Gao Wang and colleagues}]{hyperref}

\begin{document}

\title{Decoding image categories with low-density EEG and fNIRS}

    \author{Gao Wang$^{1}$, Yingying Huang$^{1,2}$, Lan Luo$^{1}$, Sayan Ghosh$^{1}$, Kevin J. Mitchell$^{1}$, Lars F. Muckli$^2$, Daniele Faccio$^{1}$}
    \affiliation{$^{1}$School of Physics \& Astronomy, University of Glasgow, Glasgow, G12 8QQ, UK.\\
    $^{2}$School of Psychology and Neuroscience, University of Glasgow, Glasgow G12 8QQ, UK\\ {*daniele.faccio@glasgow.ac.uk}}

\date{December 27, 2026}

\begin{abstract}

Noninvasive brain decoding, such as classifying seen images from brain activity, is relatively well developed with functional magnetic resonance imaging (fMRI) and to some extent also with magnetoencephalography (MEG). However, both technologies come with limitations in their accessibility, operational complexity and suitability for wearable and portable devices. %
Here we compared electroencephalography (EEG) and functional near-infrared spectroscopy (fNIRS) on a ten-class image categorisation with the explicit constraint of keeping the recording devices as simple as possible, i.e. limiting the EEG to 8 electrodes and the fNIRS to an 8$\times$8 optode arrangement. %
Each participant viewed the same 300 images from 10 different categories in a single session and repeated sessions 6--12 times. %
The EEG device with an improved ``multiscale'' EEGNet model averaged $\sim$68\% in six participants (chance 10\%) and reached up to $\sim$90\% in one participant. fNIRS results interpreted with a support vector machine ranged from 18 to 41\% in five of seven participants and stayed near chance in two. Combining ten trials of the same class increased accuracy to $\sim$90\% in one participant.
We identified a correlation score of brain activity maps that allows us to identify participants with similar brain responses to the same stimuli. Classification accuracy from cross-participant transfer showed a linear increase with this correlation score. Fusing EEG and fNIRS, recorded in separate sessions, raised accuracy over EEG-alone by $\sim$3 points on average over these five participants. %
Larger datasets hold the promise to significantly potentiate the cross-participant data-pooling, further increase accuracies and thus start to move towards fMRI-like applications in full decoding of imagery and semantics.
\end{abstract}

\maketitle

\section{Introduction}

Decoding visual content from non-invasive brain recordings is progressing from category classification towards image retrieval and reconstruction. Functional magnetic resonance imaging (fMRI) established distributed category decoding, novel-image identification and natural-image reconstruction, and large intensively sampled datasets now support generative reconstruction at finer detail \cite{haxbyDistributedOverlapping2001,kamitaniDecodingVisualSubjective2005,kayIdentifyingNaturalImages2008,miyawakiVisualImageReconstruction2008,naselarisBayesianReconstruction2009,horikawaGenericDecoding2017,allenMassive7TFMRI2022,seeligerGenerativeAdversarialNetworks2018,shenDeepImageReconstruction2019,takagiHighResolutionImage2023,scottiReconstructingMindsEye2023,scottiMindEye22024}. Magnetoencephalography (MEG) resolves visual representations at the millisecond scale and has enabled time-resolved category decoding and image retrieval \cite{vandenieuwenhuijzenMEGVisualCategory2013,cichyResolvingObjectRecognition2014,benchetritBrainDecoding2024}. Both modalities set the benchmark for performance, but scanner size, cost and operating requirements restrict their use, and the development of brain--computer interfaces (BCI), to specialised facilities.
Electroencephalography (EEG) is comparatively inexpensive and portable, with millisecond resolution but lower spatial specificity. Recent EEG studies have extended visual decoding beyond category classification to image retrieval and generative reconstruction, including texture-based and diffusion-guided approaches \cite{wakitaPhotorealisticReconstruction2021,ferranteDecodingVisualRepresentations2024,liVisualDecodingReconstruction2024}. Alongside larger representation-learning systems, compact convolutional architectures remain important when channels and training data are limited. EEGNet combines temporal and spatial filtering with relatively few trainable parameters \cite{lawhernEEGNetCompact2018}, and portable eight-channel EEG has supported image classification and reconstruction across repeated recordings \cite{guentherImageClassificationReconstruction2024}.

Functional near-infrared spectroscopy (fNIRS) measures changes in cerebral haemoglobin concentration and could offer a wearable and portable BCI for visual processing.
As in fMRI, the haemodynamic response is slower and more indirect than the electrophysiological response measured by EEG.
High-density fNIRS improves spatial sampling and has been used to decode, e.g., retinotopic position and naturalistic movie content across repeated recordings \cite{tripathyDecodingVisualInformation2021,tripathyMultisensoryNaturalisticDecoding2025}. Prior studies have also distinguished viewed-object preferences, imagined semantic categories and picture-elicited representations \cite{hosseiniDecodingWhatOne2011,rybarDecodingSemanticCategories2021,caoBrainDecodingUsing2021,huangWhichSenseDominates2024}. Targeted measurements over the ventral visual pathway also indicate that object-related optical responses can be measured under more practical acquisition conditions \cite{chaiFeasibilityStudyFunctional2024}. These results remain at an earlier stage than visual decoding with fMRI, MEG or EEG. Most fNIRS studies use binary targets, block averages or extensively sampled movies, although recent work showed classification of simple black-and-white images with high-density time-domain fNIRS \cite{arXiv2026}. %
Interpretation is also complicated by superficial and systemic physiology, which can produce task-correlated haemodynamic changes that do not reflect the targeted cortical process \cite{tachtsidisFalsePositives2016}.

Integrated wearable EEG and fNIRS systems are under active development, with progress in modular, miniaturised and shared-acquisition hardware \cite{uchitelWearableIntegrated2021}. However, two signals of different physiological origin do not necessarily carry complementary information about the image class. Reported gains from hybrid recordings depend on the task, the channels, the features, the fusion rule and the validation protocol. Most demonstrations use motor tasks or binary, block-structured contrasts \cite{fazliEnhancedHybrid2012,putzeHybridFNIRSEEGBased2014,chenAssociationConcurrentFNIRS2015,ahnMultiModalIntegrationEEGfNIRS2017,hongFeatureExtractionClassification2018,liuSystematicReviewHybrid2021,liConcurrentFNIRSEEG2022}. We therefore ask what each modality decodes on its own under a rapid image presentation protocol, and only then whether the two should be combined. Both questions depend on how decoding is evaluated. If trials of one recording are split between training and test data, the two can share recording structure. Block designs can also couple class labels to slow drift. We therefore use fold-specific preprocessing and complete held-out sessions throughout, i.e. no trial of a test session is used for training \cite{varoquauxAssessingTuning2017,liPerilsBlockDesign2021,varmaBiasError2006,snoekControlConfounds2019}.

In the spirit of attempting to understand the potential for future brain-computer interfaces, which we believe will require or at least benefit from implementation in a streamlined hardware wearable, we consider EEG and fNIRS systems that are both relatively sparse in terms of sensing channels. We start from low-density (8-electrode) EEG and report ten-class classification across held-out sessions. Our MultiScaleEEGNet combines parallel temporal filters with a deeper separable-convolution stack and, when trained on several crops of each trial at once (multiple-instance learning, MIL), outperformed the compact EEGNetv4 baseline in all six participants. We then determine the key electrodes for decoding, with the goal of determining how these generalise across participants, and thus determine that decoding performance scales directly with the correlation between activation maps across participants. %
We then investigate the performance of a low-density fNIRS system that is tested on the same task. Independent analysis of the fNIRS data indicates a much lower performance compared to EEG, which we attribute in part to the protocol that involves only a short 2-second rest period between each image presentation and that does not fully allow for haemodynamic activity to return to baseline. Notwithstanding this, reading each trial at the haemodynamic peak %
recovers information about the current image class. %
We then show that decision-level fusion with EEG improves on EEG alone, albeit with a relatively small increase in performance. Considering the relatively limited dataset size, we believe that these methods, with further development, hold promise for future BCI applications.

\section{Results}

In each session, participants viewed the same 300 images from ten classes, each shown once for 2 s and followed by 2 s of rest (Fig.~\ref{fig:pipeline}a; example images are shown in the Supplementary Material, SM). The order of images, and hence of classes, was randomised. The eight participants include six who contributed 12 EEG sessions each and two who contributed six. %
We decoded each modality with its own pipeline and tested it on complete held-out sessions, using the participant's other sessions for training and validation (Fig.~\ref{fig:pipeline}b and c; see also Methods). Recordings were carried out using a g.tec Unicorn Hybrid Black for EEG and a NIRx NIRSport 2 for the continuous-wave (CW) fNIRS measurements.

\begin{figure*}[htp]
\centering
\includegraphics{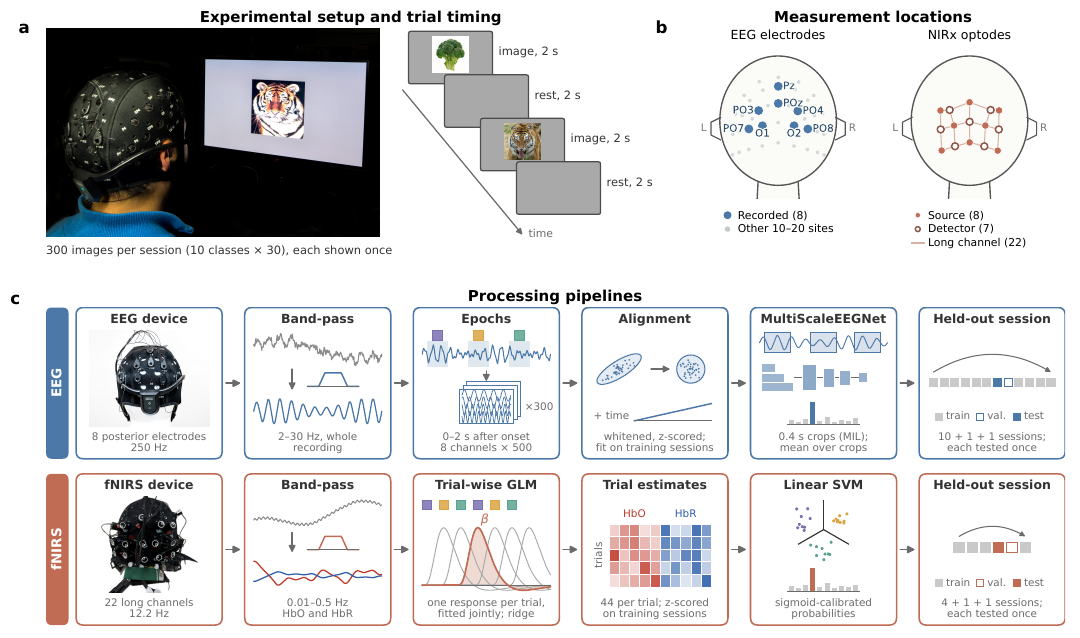}
\caption{\label{fig:pipeline}\textbf{Experimental setup and processing pipelines.}
\textbf{a,} Experimental setup and trial timing: each session showed 300 images from ten classes, each for 2 s followed by 2 s of rest on a mid-grey screen. The participant wears an EEG device, with eight posterior electrodes or an 8$\times$8 optode fNIRS device (NIRx NIRSport 2). The photographs of the setup and of the two devices (c) were taken by the authors; the two stimuli are from the experimental set~\cite{guentherImageClassificationReconstruction2024} (SM).
\textbf{b,} Measurement locations of EEG and fNIRS over the occipital region. Blue markers are the eight EEG electrodes within the international 10--20 system, and grey markers are other 10--20 positions. In the fNIRS montage, filled markers are sources, open markers are long-path detectors and lines are the 22 long channels (19.9 to 43.6 mm); the eight short-separation channels, about 8 mm from each source, are not drawn. EEG and fNIRS were recorded in separate sessions.
\textbf{c,} Schematic processing pipelines for EEG (top) and fNIRS (bottom), from the device to the test on a held-out session (Methods). Alignment, which whitens the channels' mean covariance, and z-scoring are fitted on the training sessions only. Each session is tested once, with the next session used for validation and the others for training. MIL, multiple-instance learning; GLM, general linear model; SVM, support vector machine; HbO and HbR, oxygenated and deoxygenated haemoglobin. }
\end{figure*}

\subsection{Eight-electrode EEG decoding}

\begin{figure*}[htp]
\centering
\includegraphics{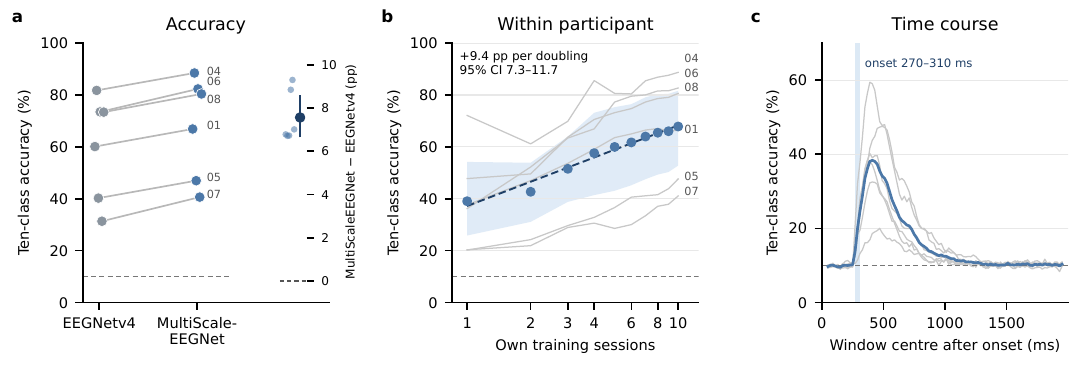}
\caption{\label{fig:eeg_architecture}\textbf{EEG decoding: accuracy, training data and timing.}
\textbf{a,} Ten-class accuracy in held-out sessions for MultiScaleEEGNet (trained with multiple-instance learning, MIL) and for EEGNetv4 in the six 12-session participants (mean of 12 sessions and of three training runs with different random seeds; each grey line joins the two values of one participant, labelled by subject number). Right axis, each participant's MultiScaleEEGNet$-$EEGNetv4 difference in percentage points (pp; light points) and their mean with a 95\% confidence interval from resampling with replacement (bootstrap CI; dark point and bar); the dashed line marks no difference. \textbf{b,} Accuracy against the number of the participant's own training sessions (grey lines, labelled by subject number). Points are means over participants, the shaded band is their bootstrap 95\% CI, and the dark dashed line is a straight-line fit on the logarithmic axis, whose slope is the gain per doubling. \textbf{c,} Accuracy of a linear classifier (shrinkage linear discriminant) trained on successive 100 ms windows (20 ms steps) after a causal band-pass, plotted at the window centre (six participants, grey; mean, blue). The shaded band spans the six onset estimates, which depend on the filter (SM). Grey dashed lines mark 10\% chance.}
\end{figure*}

\textbf{Decoding within a participant.} With eight posterior electrodes (Fig.~\ref{fig:pipeline}b), we decoded the ten classes from single trials with an accuracy of \EEGMainAccuracy{} in held-out sessions (mean of the six 12-session participants, range \EEGMainAccuracyRange{}; chance 10\%; Fig.~\ref{fig:eeg_architecture}a). The decoder is MultiScaleEEGNet, i.e. a modification of EEGNet~\cite{lawhernEEGNetCompact2018} with parallel temporal filters and a deeper separable-convolution stack (see SM for a schematic and description). We trained MultiScaleEEGNet on several 0.4 s crops of each trial at once (multiple-instance learning, MIL) and, at test, averaged its output over all crops of a trial (Methods). %
These six participants saw the same image order in every session. Subject-04 also recorded sessions with a new random order and achieved a similar decoding accuracy as in the repeated-order sessions (see SM).

MultiScaleEEGNet was more accurate than EEGNetv4, the reference implementation of EEGNet adopted by Guenther et al.~\cite{guentherImageClassificationReconstruction2024}, in all six participants (Fig.~\ref{fig:eeg_architecture}a). The difference was \MILArchMeanDeltaPP{} percentage points on average (95\% CI, \MILArchCILowPP{} to \MILArchCIHighPP{}).

We also tested a hybrid convolutional and Transformer network adapted from Xue et al.~\cite{xueHybridLocalglobalNeural2024} by adding a squeeze-and-excitation block and modifying several other layers (see SM). This reached \EEGVariantHybridAccuracy{}, therefore also outperforming EEGNetv4. %

Figure~\ref{fig:eeg_architecture}b shows that accuracy increased log-linearly with the amount of the participant's own training data. In the six 12-session participants, it rose from \EEGLearningWithinOne{} with one training session (300 trials, 20 min) to \EEGLearningWithinTen{} with ten, i.e. a relatively significant gain of \EEGLearningWithinSlope{} per doubling of training sessions (95\% CI, \EEGLearningWithinSlopeCI{}). %

\textbf{Time scales at which decoding is possible.} We established that class information appeared in the EEG within $\sim300$ ms. We trained a linear classifier on successive 100 ms windows, after a causal band-pass filter so that later activity could not spread backwards in time (see SM). Its accuracy first exceeded chance in windows centred \EEGCausalOnsetRange{} after image onset in all six participants and peaked within 500 ms (Fig.~\ref{fig:eeg_architecture}c). Windows centred at or before 150 ms were at chance (participant means \EEGEarlyWindowRange{}). %

\begin{figure*}[htp]
\centering
\includegraphics{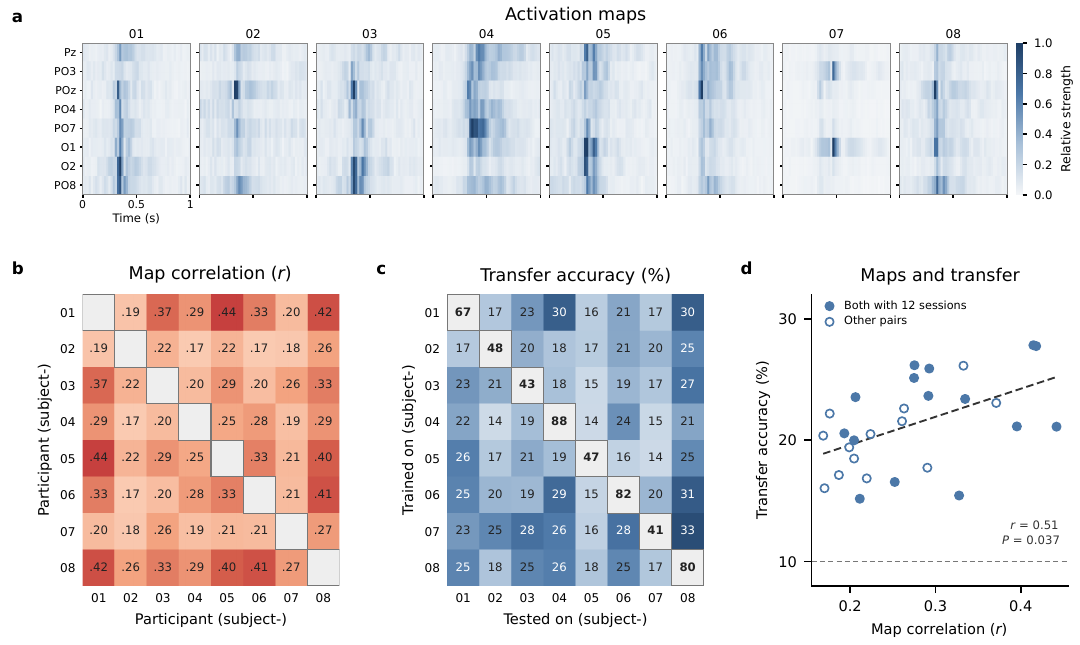}
\caption{\label{fig:eeg_patterns}\textbf{EEG activation patterns and transfer between participants.}
\textbf{a,} Strength of each participant's activation pattern by channel and time after image onset (participants labelled by subject number). The pattern is the covariance, over held-out trials, between the decoder's input and its output for a class; its strength is the root mean square over the ten classes, relative to the participant's largest value. %
\textbf{b,} Pearson correlation between the maps of two participants (SM). \textbf{c,} Accuracy (\%) of the decoder trained on one participant (rows) and tested on another (columns); the diagonal gives each participant's own held-out sessions. The decoders of subject-02 and subject-03 were trained on four sessions, the others on ten. \textbf{d,} Map correlation of each pair of participants against their transfer accuracy; filled points are pairs of two 12-session participants. The dark dashed line is a straight-line fit over the 28 pairs, with their correlation and its permutation $P$; the grey dashed line denotes 10\% chance. }
\end{figure*}

\textbf{EEG activation patterns and decoding across participants.} To examine which EEG signals are significant for decoding, we computed the activation patterns~\cite{haufeInterpretationWeightVectors2014} shown in Fig.~\ref{fig:eeg_patterns}a and calculated as the covariance, over held-out trials, between the decoder's input at each channel and time and its output for each class. In six of the eight participants the map was reproducible and was strongest \EEGPatternPeakRange{} after image onset, just after class information first appeared (SM). %
The activation patterns differ between participants and correlated at only $r=\EEGPatternBetweenR{}$ on average (with a range of \EEGPatternBetweenRRange{}, see Fig.~\ref{fig:eeg_patterns}b).

Therefore, recordings from other participants are less useful for decoding than the participant's own recordings. Figure~\ref{fig:eeg_patterns}c shows the transfer accuracy across all participants, i.e. the average classification accuracy when measurements from one participant are used for classification based on a model trained on one of the other participants. All off-diagonal values in the matrix are significantly lower than the diagonal values (same participant for training and testing; sign-flip test over the eight participants, $P=\EEGTransferOwnP{}$). However, we found that transfer accuracy increases linearly with the correlation between activation patterns across participants, Fig.~\ref{fig:eeg_patterns}d. This provides a potential indicator or rule for cross-participant transfer decoding of brain signals. %

\subsection{Low-density fNIRS decoding}

\begin{figure*}[t]
\centering
\includegraphics{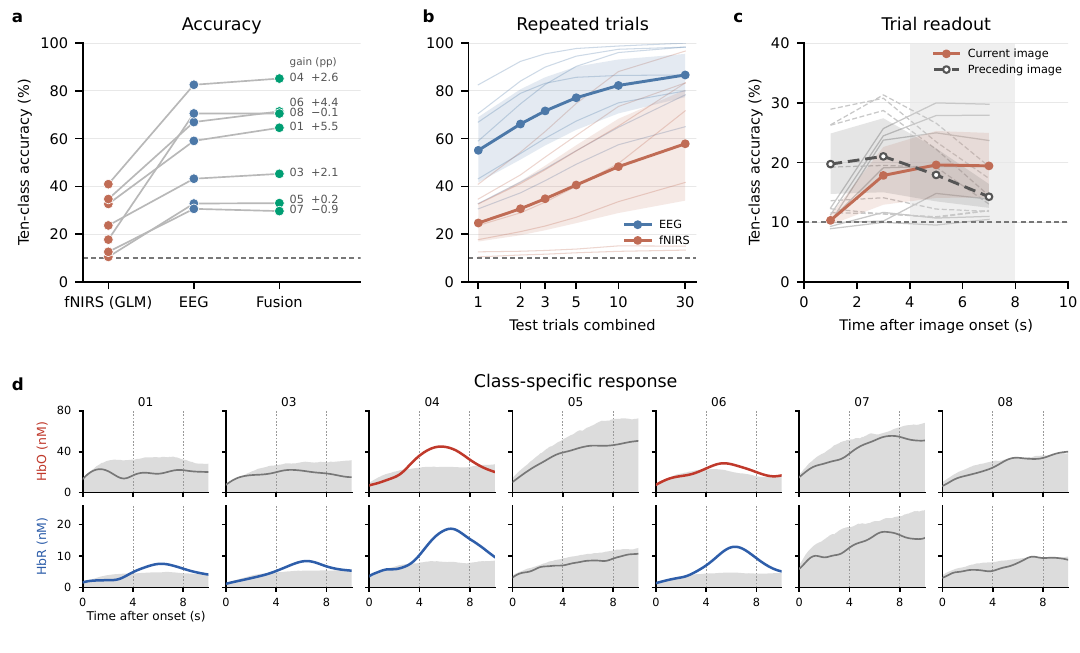}
\caption{\label{fig:nirx_mechanism}\textbf{fNIRS and EEG accuracy, their fusion, with repeated trials, and timing of the class-specific response.}
\textbf{a,} Mean ten-class accuracy of each of the seven participants over six held-out sessions, with fNIRS alone (trial-wise GLM), EEG alone (six sessions paired with the fNIRS sessions; Methods) and their fusion with the EEG weight chosen on the validation session; lines join a participant, labelled by subject number and by the fusion-minus-EEG difference in percentage points (pp). \textbf{b,} Accuracy of the single-trial EEG and fNIRS classifiers when their outputs for several test trials of one class were combined (logarithmic axis; SM). \textbf{c,} Accuracy of a flat fNIRS window (the signal samples of a fixed interval, with no response model) in successive 2 s bins after image onset (plotted at the bin centres), for the viewed image (current) and the image before it (preceding). In b and c, thin lines are participants (six-session means) and thick lines are the mean over the seven participants with a participant-bootstrap 95\% confidence band. The grey band in c marks 4 to 8 s after onset. \textbf{d,} The measured signal, without a classifier: the spread of the ten class-mean HbO and HbR responses of each participant (line; columns are labelled by subject number), drawn over the 95th percentile of the same spread in 200 within-session label permutations (grey area). The line is coloured where its mean over 4 to 8 s (dotted lines) exceeded all 200 permutations (SM). Dashed lines in a to c denote 10\% chance.}
\end{figure*}

\textbf{Decoding within a participant.}
Seven participants each completed six sessions with a NIRx montage of 22 long and 8 short source--detector pairs over the posterior scalp, which recorded oxygenated and deoxygenated haemoglobin (HbO and HbR). Because the responses of neighbouring images in time overlap, we estimated the HbO and HbR response to each trial with a general linear model (GLM) of the haemodynamic response. The GLM fits the expected response of every trial jointly over the session, so that overlapping responses are assigned to their own trials. %
We decoded the image class with a linear support vector machine (SVM). Its input is 44 standardised values per trial, one HbO and one HbR estimate for each of the 22 long channels. It was trained on four of the participant's sessions, the settings were chosen on a fifth, and it was tested on the sixth, in turn for each of the six sessions (Methods).
Ten-class accuracy was %
\NIRxPrimaryAboveChanceRange{} in five of seven participants and stayed within three points of 10\% chance in the other two (Fig.~\ref{fig:nirx_mechanism}a). %

These accuracies are for single trials. Combining the outputs of the single-trial classifier over ten test trials of one class raised fNIRS accuracy from \NIRxPoolOneMean{} to \NIRxPoolTenMean{} on average and to \NIRxPoolTenBest{} in subject-04 (Fig.~\ref{fig:nirx_mechanism}b). EEG accuracy on the same sessions rose from \EEGPoolOneMean{} to \EEGPoolTenMean{} (SM).

\textbf{Time scales at which decoding is possible.} A key factor to consider in the fNIRS case is that the relatively long haemodynamic response function (5--15 seconds) implies that at any given time, the data recorded from the optical channels encode information from more than one image when these are shown at 4-second intervals. %
We tested the classifier in successive 2 s bins after onset and found that current-image accuracy was largest 4 to 8 s after onset (Fig.~\ref{fig:nirx_mechanism}c).
The first bin did not contain information about the current image (\NIRxCurrentBinZeroTwoRange{} across participants) but did carry information from the preceding one (up to \NIRxPreviousBinZeroTwoMax{}). And indeed, a classifier trained on the window from 0 to 4 s after onset predicted the preceding image better than the viewed one in every participant (SM).
The HbO and HbR measured signal showed the same timing without a classifier, as seen in the spread of the ten class-mean responses at each time after onset (Fig.~\ref{fig:nirx_mechanism}d). Where fNIRS encoded a class-specific response, it peaked \NIRxClassPeakRange{} after image onset. Over 4 to 8 s, this signal exceeded that of all 200 label permutations ($P=1/201$) in four participants, for HbR in all four and for HbO in two (coloured lines in Fig.~\ref{fig:nirx_mechanism}d). These four were among the five most accurate participants. %

\begin{figure*}[t]
\centering
\includegraphics{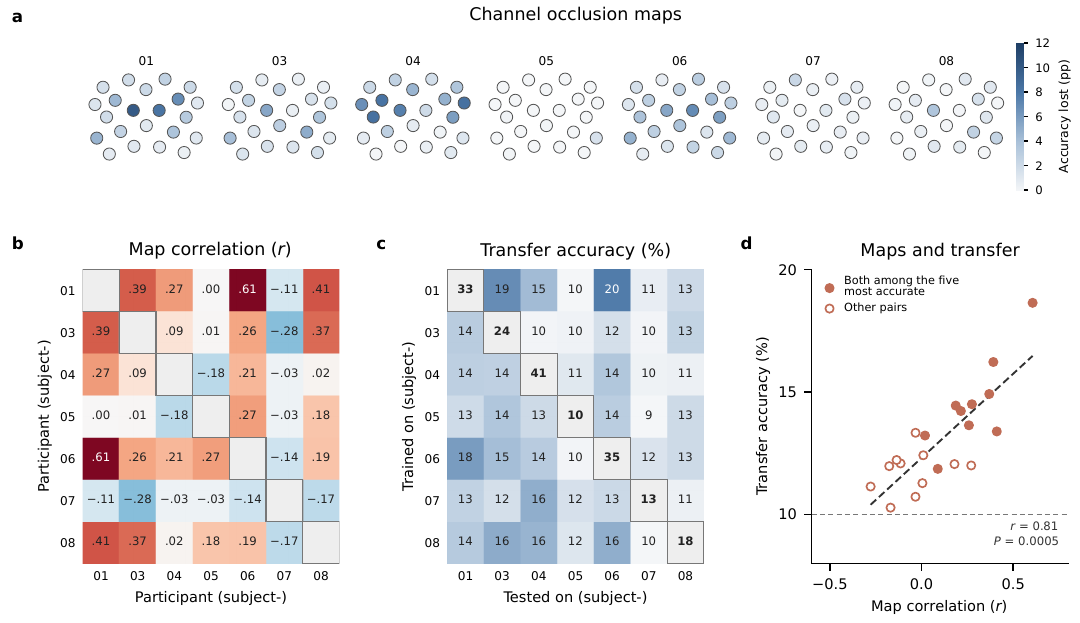}
\caption{\label{fig:nirx_maps}\textbf{fNIRS channel occlusion maps  and transfer between participants.}
\textbf{a,} Accuracy lost by each participant's classifier when the HbO and HbR estimates of one of the 22 long channels were set to zero after standardisation in the held-out session (mean of six held-out sessions; participants labelled by subject number). Channels are drawn at their positions in the nominal montage, as in Fig.~\ref{fig:pipeline}b. \textbf{b,} Pearson correlation over the 22 channels between the maps of two participants. \textbf{c,} fNIRS accuracy (\%) of a classifier trained on one participant (rows) and tested on the held-out session of another (columns); the diagonal gives each participant's own held-out sessions. \textbf{d,} Map correlation of each pair of participants against their transfer accuracy, averaged over the two directions; filled points are the pairs among the five most accurate participants. The dark dashed line is a straight-line fit over the 21 pairs, with their correlation and its permutation $P$; the grey dashed line denotes 10\% chance. }
\end{figure*}

\textbf{fNIRS occlusion maps and decoding across participants.} Each participant's classifier relied on its own unique set of channels, shown in Fig.~\ref{fig:nirx_maps}a. The fNIRS classifier receives one HbO and one HbR estimate per channel, with no time course. We therefore asked which channels it needs, whereas for EEG we asked what signal the decoder uses at each channel and time (Fig.~\ref{fig:eeg_patterns}a). We obtained an occlusion map~\cite{zeilerVisualizingUnderstanding2014} by setting both HbO and HbR estimates to zero in one long channel at a time (after standardisation in the held-out session) and measuring how much accuracy fell. In the five most accurate participants, the maps of the odd and of the even held-out sessions correlated at $r$ of \NIRxMapSplitHalfTopRange{}, and the largest loss for one channel was \NIRxMapMaxLossTopRange{} percentage points. The maps of subject-05 and subject-07, whose accuracy was near chance, did not show relevant correlations across sessions ($r$ of \NIRxMapSplitHalfNearChance{}). %
Figure~\ref{fig:nirx_maps}b shows the matrix of occlusion map correlation values across the participants. The matrix of transfer accuracies, i.e. the classification accuracies for a given participant when training data is used from another participant, is shown in Fig.~\ref{fig:nirx_maps}c. In a similar vein to the results shown with EEG, we found that transfer accuracy correlates well with occlusion map correlation, as shown in Fig.~\ref{fig:nirx_maps}d.
Part of the class information in the fNIRS response is therefore common to participants. %

\subsection{Decision-level EEG--fNIRS fusion}

Fusing the low-density optical signal with EEG raised accuracy by \NIRxFusionValAlphaMeanGainPP{} percentage points on average over the seven participants, a gain that a sign-flip test over participants did not distinguish from zero ($P=\NIRxFusionCohortP{}$). Because the EEG and fNIRS sessions were recorded separately, we paired their trials by the image shown, so that each pair corresponds to the same picture seen in two sessions. %
For every paired trial we combined the class probabilities of the two classifiers as a weighted sum of their logarithms. The EEG weight was chosen for each fold on the validation session (chosen values \NIRxValAlphaRange{}; Methods). Across the seven participants, accuracy changed by \NIRxFusionGainRange{} percentage points (Fig.~\ref{fig:nirx_mechanism}a; SM). In the five participants with the most accurate fNIRS, %
the mean gain was \NIRxFusionTopFiveMeanGainPP{} points ($P=\NIRxFusionTopFiveP{}$). %

\section{Discussion and conclusions}
We have investigated the use of EEG and fNIRS for decoding classes of seen images.
Eight electrodes decoded the ten classes at \EEGMainAccuracy{} when the decoder was trained on the participant's own sessions, reaching close to 90\% for one participant. Our bespoke MultiScaleEEGNet outperforms the SoA EEGNetv4 on our data, as did also a combined convolutional and Transformer model. When testing the same image presentation protocol on low-density CW-fNIRS, we achieved significantly (of order 50\%) lower accuracy. This is possibly due at least in part to the pace (2 seconds viewing, 2 seconds rest) of the images, which is considerably shorter than the canonical haemodynamic response times. We showed that a GLM approach can disambiguate the current image from previous images (SM), yet this task does pose higher demands on the signal-to-noise ratio (SNR). Indeed, we observed that when combining 10 trials of the same class, the accuracy rose considerably, basically in line with the single-trial EEG performance and with one participant reaching $\sim$90\%. Our results therefore show that even low-density CW-fNIRS already has the potential to achieve significant performance given the right data and processing.

It probably does not come as a surprise that we claim that better SNR will help with brain decoding tasks. However, the marked improvement in fNIRS classification accuracy obtained by combining repeated observations demonstrates that reproducible class-specific information is retained even in low-density optical recordings. This suggests that measurement sensitivity and the ability to extract this information from individual trials represent important opportunities for further improvement.

A separate data augmentation approach involves combining data from multiple participants. We have quantitatively assessed the similarity of brain activity for both EEG and fNIRS and observed a clear increase in transfer accuracy that scales with the correlation between the data-sharing participants' brain activity maps. Whilst a targeted combination of participants based on highly correlated maps has not yet shown an increase of the transfer accuracy beyond the accuracies obtained on self-trained models, this approach of identifying ``compatible'' datasets holds promise for future large datasets.

A comment is due on the weak or absent fNIRS responses in some participants, a trend that has been reported before~\cite{chaiFeasibilityStudyFunctional2024}. About one in six adults had near-zero responses in a lateral occipital channel during image viewing, which the authors attributed to poor signal quality. Optical signal quality depends on hair and skin~\cite{yucelQuantifyingImpactHair2025}. In our two participants the signal before image onset was noisier than in any other participant, whereas their scalp coupling index was within the others' range (SM). Poor optode coupling is therefore unlikely to explain their near-chance accuracy, although a noisier signal might. Interestingly, the same participants also had the lowest EEG accuracy, indicating the possibility that other factors might be at play, including the ability to maintain focus and attention on the images. This is a factor that could be monitored in future experiments with eye-tracking systems.

We also fused the EEG and fNIRS signals with some success, although the gain over EEG-alone was modest. This is most likely due to the imbalance, i.e. high EEG accuracy on the one hand and the significantly lower (single-shot) fNIRS accuracy on the other. The fact that we do see an increase in accuracy after fusion suggests that the two signals potentially hold different information, but this question should be addressed in future work with a more balanced starting point where EEG and fNIRS start on equal footing.
This result is consistent with hybrid EEG--fNIRS work in which the benefit of combining modalities varied across tasks and fusion approaches \cite{ahnMultiModalIntegrationEEGfNIRS2017,liuSystematicReviewHybrid2021,liConcurrentFNIRSEEG2022}.

Taken together, these results demonstrate the potential of low-density EEG and fNIRS for non-invasive, wearable brain--computer interfaces. Using a common visual classification benchmark, we achieved ten-class decoding accuracies approaching 90\% in individual participants, with single-trial EEG and with repeated observations for fNIRS. The marked improvement in fNIRS accuracy obtained by combining repeated observations is particularly encouraging, as it demonstrates that reproducible class-specific information is retained even in low-density optical measurements under rapid stimulus presentation. Together with the systematic improvement in EEG decoding observed with increasing training data, these results suggest that advances in measurement sensitivity, larger datasets and improved signal extraction methods could substantially extend the capabilities of wearable brain decoding.

An important direction for future work is to establish whether these capabilities extend from the classification of externally presented images to the decoding of internally generated representations, including imagined objects and inner speech. Such an extension would open the possibility of thought-mediated interaction with the external environment. In our experiments, discriminative information was available within a few hundred milliseconds for EEG and on a timescale of several seconds for fNIRS, reflecting the different physiological processes probed by the two modalities. Whilst real-time decoding remains to be demonstrated, these timescales suggest opportunities for a range of applications, from the selection of discrete environmental commands to human--AI interaction, including task initiation and the provision of neural feedback.

More broadly, our results suggest that the development of practical wearable brain--computer interfaces may depend as much on improving the quality and interpretation of the information acquired from a small number of sensors as on increasing the number of sensors themselves.

\section*{Methods}

\textbf{Participants and ethics.}
The study used anonymised participant identifiers throughout the analysis and source-data tables. Eight participants (four female, four male) contributed EEG, low-density fNIRS or both (SM) and were 20--40 years of age. Participants reported normal or corrected-to-normal vision, provided written informed consent and completed an analysable recording; no exclusion criteria were prespecified. Data collection was approved by the University of Glasgow Ethics Committee (approval no. 300230193).

\textbf{Experimental paradigm and procedures.}
The visual task contained ten classes of the 20-class dataset of Guenther et al.~\cite{guentherImageClassificationReconstruction2024}: Airliner, Basketball, Broccoli, Face, Jack-o'-lantern, Pizza, Red wine, School bus, Strawberry and Tiger. Each session presented each of the 300 images once (30 per class) in a seeded random order without constraints on consecutive classes. Each image was shown for 2 s, as in Guenther et al., followed by a 2 s rest period. Square images subtended about 16 to 22$^\circ$ at viewing distances of 50 to 70 cm, and the screen was a uniform mid-grey between them (display details in the SM). Participants were asked to keep still and attend to the images; no fixation point was shown, and eye movements were not recorded. EEG and fNIRS were acquired in separate sessions using matched stimulus protocols. %
The image order used in each session is given in the SM.

\textbf{Data acquisition.}
EEG was recorded with a portable eight-channel g.tec Unicorn Hybrid Black system at 250 Hz. Conductive-rubber electrodes were positioned at PO8, O2, O1, PO7, PO3, POz, PO4 and Pz according to the international 10--20 system, with reference and ground electrodes on the mastoids. The primary fNIRS recordings used a NIRx NIRSport 2 continuous-wave system (NIRx Medizintechnik GmbH, Berlin, Germany) with Aurora acquisition software, sampling at 12.21 Hz at wavelengths of 760 and 850 nm. The montage was the manufacturer's standard occipital 8$\times$8 template, with eight sources and eight detector positions; the eighth detector position is dedicated to the short-separation channels. This provides 30 channels: 22 long source--detector pairs of 19.9 to 43.6 mm across the seven long-path detectors, and 8 short-separation pairs of 7.1 to 8.7 mm, one at each source. The optodes sit at 10--20 sites over occipital and parieto-occipital cortex, so the two modalities cover the same posterior scalp. On the ICBM-152 template, \NIRxCorticalOccipitalChannels{} of the \NIRxLongChannels{} long channels project onto occipital cortex and the remaining \NIRxCerebellarChannelsWord{}, the most inferior, onto the cerebellum (SM). HbO and HbR concentration changes were computed online by the Aurora software (version 2025.2.5), whose export does not record the conversion parameters. Acquisition, export, sensor-layout, epoching and timing details are given in the SM.

\textbf{Dataset construction.}
The low-density fNIRS cohort comprised seven participants (same participants as for the EEG study with the exception of subject-02), each with six sessions of 300 trials. Because EEG and fNIRS were recorded in separate sessions, each fNIRS trial was paired with an EEG trial in which the same participant viewed the same image. For subject-03 and subject-04, the paired EEG and fNIRS sessions showed the images in the same order. For the other five participants the order differed, so the EEG trials were reordered to match the images of the fNIRS session (SM).

Six participants (subject-01, subject-04, subject-05, subject-06, subject-07 and subject-08) each contributed 12 EEG sessions with the same image order, which were used to compare the EEG models. Subject-02 and subject-03 contributed six EEG sessions each, used in the learning curves and Fig.~\ref{fig:eeg_patterns}.

\textbf{EEG preprocessing and classification.}
Only the 2 s post-onset EEG interval entered the classifier. Each continuous recording was mean-centred and band-passed from 2 to 30 Hz (fourth-order zero-phase Butterworth) before the trials were cut. Within each fold of the within-participant analyses, Euclidean alignment \cite{heTransferLearningBCI2020}, which whitens the channels' mean covariance, and channel-wise standardisation were fitted on the training sessions only and applied unchanged to the others. An added input channel gave each sample's time since onset. No trials or channels were rejected, and no ocular-artefact correction was applied.

For EEG decoding we used ``MultiScaleEEGNet'', a compact temporal--spatial convolutional model derived from EEGNet \cite{lawhernEEGNetCompact2018} that adds parallel temporal filters combined with depthwise spatial filtering and residual depthwise-separable blocks. It was trained with multiple-instance learning (MIL): each batch held five random 100-sample crops of each of 60 trials, the loss scored each trial's mean crop log-probability, and pairs of trials were blended (mixup). The recipe was developed on subject-07's leave-one-session-out results, which informed its epoch count, crops per trial, test crop grid, depth and widths (SM).

Training ran for a fixed 40 epochs and kept a running average of the weights, and the test session was scored once. %

The decoder was compared with the EEGNetv4 implementation used by Guenther et al. \cite{lawhernEEGNetCompact2018,guentherImageClassificationReconstruction2024}, trained on the same folds with the single-crop profile. This profile was tuned for MultiScaleEEGNet on subject-01 and kept the checkpoint with the lowest trial-level negative log-likelihood (NLL) on the validation session (SM). The comparison used six participants, 12 folds and three random initialisations, with accuracy averaged over seeds per participant.

\textbf{fNIRS preprocessing and classification.}
The analysis used all 22 long channels, with HbO and HbR as separate features. Controls with the short channels are described in the SM. The continuous fNIRS time series were filtered with a zero-phase Butterworth band-pass from 0.01 to 0.50 Hz.

We then estimated the response to each trial with a general linear model (GLM), the standard regression approach for separating haemodynamic responses that overlap in time \cite{fristonEventRelatedFMRI1998}. The GLM describes the signal of each channel over a whole session as the sum of one haemodynamic response per trial and a slow drift. The expected shape of each response is the 2 s image presentation convolved with a standard haemodynamic response function (double-gamma function with peak at $\sim 5$ s), and the drift is a third-order polynomial. Fitting this model to the signal gives the amplitude of the response to each trial, with all trials of the session fitted together (least-squares-all estimation \cite{mumfordDeconvolvingBOLD2012}). Each trial is then described by 44 amplitudes, one for HbO and one for HbR in each of the 22 channels.

We made one addition to the standard GLM. Because the images were only 4 s apart, the responses to neighbouring trials overlap strongly and their fitted amplitudes are noisy. We therefore added a ridge penalty, which reduces this noise by limiting the size of the amplitudes. In this paper, GLM always refers to this version.

The 44 amplitudes were standardised and classified by a linear support vector machine (SVM) whose scores were converted to probabilities by a fitted sigmoid \cite{niculescuMizilPredictingGood2005}. The strength of the ridge penalty, the delay of the response function and the SVM's $C$ were chosen for each fold on the validation session (SM). The time courses in Fig.~\ref{fig:nirx_mechanism}c and d use the filtered signal directly, without the GLM, to show when the information appears (SM).

\textbf{Session-level evaluation and EEG--fNIRS pairing.}
In each fold, one complete session was held out for testing, the next session was used for validation and all remaining sessions for training, giving 10+1+1 and 4+1+1 structures for 12- and six-session datasets, respectively. Every session was tested once. Paired EEG and fNIRS models were scored on the same stimuli in each held-out session. Accuracy was computed from all held-out predictions. The statistical tests are described in the SM.

The learning curves (Fig.~\ref{fig:eeg_architecture}b, SM) used the same MIL profile with one training seed. The activation patterns (Fig.~\ref{fig:eeg_patterns}a) are the covariance between each fold model's input and its class outputs over the held-out session~\cite{haufeInterpretationWeightVectors2014} (SM). %

\textbf{Decision-level fusion.}
For each paired trial, the EEG probabilities, rescaled on the validation session, and the fNIRS probabilities were combined as a weighted sum of their log-probabilities. For each fold, we chose the EEG weight that gave the highest fused accuracy on the validation session (0 to 1, steps of 0.05) and applied it to the test session. Gains over EEG were defined per held-out session (see SM).

\section*{Acknowledgements}

G.W., Y.H. and L.L. acknowledge support from the China Scholarship Council. D.F. acknowledges support from the Royal Academy of Engineering Chair in Emerging Technologies programme and the UK Engineering and Physical Sciences Research Council (grants EP/T00097X/1, EP/Y029097/1 and EP/Z533166/1).

\section*{Author contributions}

G.W. contributed to experimental design, conceptualization, methodology, EEG data acquisition, EEG--fNIRS data analysis, and manuscript drafting and revision.
Y.H. acquired the fNIRS data and edited and revised the manuscript.
L.L. contributed to acquiring the EEG and fNIRS data and development of MultiScaleEEGNet.
S.G. adapted the hybrid network, developed its training recipe and made the first analysis relating electrode maps to transfer between participants.
K.J.M. contributed to EEG/fNIRS experimental design.
L.F.M. contributed to conceptualization.
D.F. contributed to conceptualization, manuscript revision, project coordination and funding acquisition. All authors read and approved the final manuscript.

\section*{Declaration of the use of AI}

The authors designed the study and analyses, made all analytical decisions and take full responsibility for the work. AI was used to assist with writing, debugging analysis code and language editing. The person image in Fig.~S1 is a fictional portrait generated with AI (OpenAI).

\section*{Competing interests}

The authors declare no competing interests.

\nocite{songEEGConformerConvolutional2023,prahlTabulatedMolarExtinction1999,polloniniAuditoryCortexActivation2014,tzourioMazoyerAAL2002,kittlerCombiningClassifiers1998,vanDrielHighpassFiltering2021,xieVisualCategoryRepresentations2022,combrissonExceedingChanceLevel2015}
\bibliography{references}

\clearpage
\onecolumngrid
\setcounter{section}{0}
\setcounter{figure}{0}
\setcounter{table}{0}
\setcounter{equation}{0}
\renewcommand{\thefigure}{S\arabic{figure}}
\renewcommand{\thetable}{S\arabic{table}}
\renewcommand{\theequation}{S\arabic{equation}}
\renewcommand{\theHsection}{SM.\arabic{section}}
\renewcommand{\theHfigure}{SM.\arabic{figure}}
\renewcommand{\theHtable}{SM.\arabic{table}}
\renewcommand{\theHequation}{SM.\arabic{equation}}
\begin{center}
{\large\bfseries Supplementary Material}
\end{center}

\section{Supplementary Methods}

\subsection{Participants, datasets and analysis roles}\label{secS:dataset}

Eight anonymised participants (four female, four male) contributed EEG, low-density fNIRS or both. The datasets share participants but were analysed as separate evidence sets (Table~\ref{tabS:datasets}). The low-density fNIRS cohort comprises all participants except subject-02. Every session contained 300 trials, one for each of the 300 images, in a random order with no constraint on consecutive classes. A seed fixed this order. Repeated-sequence data used seed 1, so the order was the same in every session. The complete session-specific-sequence series used seeds 3--14, one per session. Of these, seeds 3--8 defined every low-density NIRx session and the six session-specific EEG sessions of subject-02 and subject-03. For fusion, subject-03 and subject-04 had EEG sessions with the same seeds as their fNIRS sessions, which were paired session by session (seed-matched). The other five participants had none, so their fNIRS sessions were paired with their earliest six repeated-sequence EEG sessions by reordering trials on image identity (image-matched).

\begin{table*}[b]
\caption{\label{tabS:datasets}\textbf{Datasets used by the main and Supplementary analyses.} Sessions and trials are per participant; every session contained 300 trials. Low-density fNIRS sessions used seeds 3--8, and the EEG partners of the image-matched pair are repeated-sequence sessions. The EEG learning curves use the 12 repeated-sequence sessions of the architecture cohort and the six session-specific-sequence EEG sessions of subject-02 and subject-03.}
\footnotesize
\begin{ruledtabular}
\begin{tabular}{llllcc}
Analysis set & Subject & Recording & Sequence & Sessions & Trials \\
\hline
EEG architecture cohort & 01, 04, 05, 06, 07, 08 & EEG & repeated & 12 & \ArchitectureTrialsPerSubject{} \\
Low-density, seed-matched & 03, 04 & NIRx + EEG & session-specific & 6 & 1800 \\
Low-density, image-matched & 01, 05, 06, 07, 08 & NIRx + EEG & session-specific & 6 & 1800 \\
Sequence-reuse control & 04 & EEG & session-specific & 12 & 3600 \\
EEG learning curves & 01--08 & EEG & both & 6--12 & 1800--3600 \\
\end{tabular}
\end{ruledtabular}
\end{table*}

\subsection{Representative stimulus examples}

\begin{figure}[b]
\centering
\includegraphics{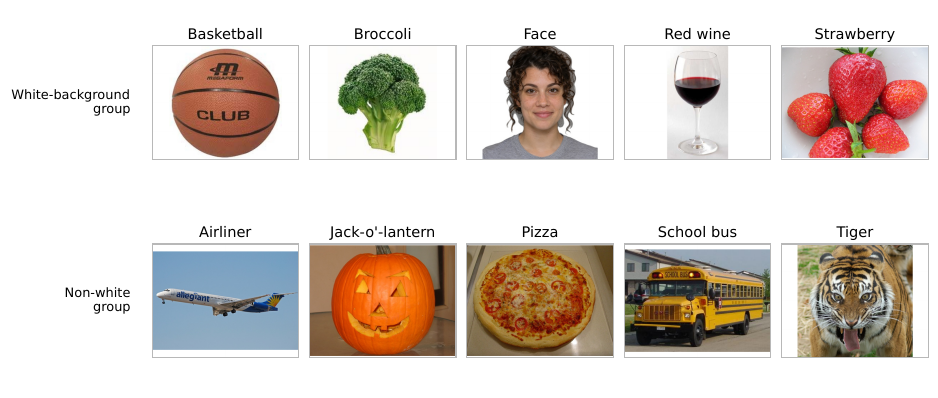}
\caption{\label{figS:stimulus_examples}\textbf{Representative examples from the ten stimulus classes.}
One experimental image per class except Face, chosen without reference to classifier outcomes as the image closest to the class RGB mean after aspect-preserving white padding. The Face example is a fictional portrait generated with an AI image generator (Codex, OpenAI); it was not shown in the experiment and replaces the photographs of people that were. The top row is the white-background group and the bottom row the non-white group.}
\end{figure}

The ten-class stimulus set was taken from the source EEG dataset~\cite{guentherImageClassificationReconstruction2024} and contained 30 images per class. As reported there, nine object categories were drawn from ImageNet and the face images came from a CC0-licensed Kaggle dataset. Figure~\ref{figS:stimulus_examples} shows one example from each class. The top row holds the five classes whose images mostly have a white background, in the order used in Fig.~\ref{figS:nirx_confusion}a; the grouping is descriptive.

\subsection{Acquisition, synchronisation and EEG event timing}\label{secS:acquisition}

EEG was acquired with conductive-rubber electrodes operated in wet mode, with disposable reference and ground electrodes over the mastoids. Electrode contact quality was checked in Unicorn Recorder. EEG samples were streamed via Unicorn LSL and acquired through the \texttt{pylsl} Python interface. Stimulus-event times were recorded relative to PsychoPy's core clock. Stimuli were shown on a 26.5-inch ASUS ROG Swift OLED PG27AQDP in the EEG and low-density fNIRS sessions and on a 24-inch monitor in the session-specific EEG sessions of subject-02 and subject-03. Images were square and 0.59 of the screen height (19.5 cm on the 26.5-inch display). For the low-density sessions, the same presentation program acquired the NIRx Aurora stream over LSL and aligned it with the display-flip times by LSL clock correction. The available experimental records do not give the exact software versions.

The fNIRS sources were light-emitting diodes and the detectors silicon photodiodes. The eight sources were switched on one at a time, in eight steps per frame, and this configuration was the same in every session.

Main-text Fig.~1b draws the NIRx montage from the manufacturer's probe file, which is provided with the source data. Sources sit at the 10--20 sites PPO5h, PO9, O1, POz, Iz, O2, PPO6h and PO10, and long-path detectors at PO7, PO3, I1, Oz, I2 and PO8. A seventh detector mirrors PO3, lies 5 mm from PO4 and is unlabelled in the probe file. The montage is drawn in the coordinate frame of the EEG diagram by fitting the ten labelled sites that both systems share (largest residual 3.6 mm).

All \EEGTimingAnonymousSessions{} recorded EEG sessions were processed in the same way, and 96 of them were analysed. To match the number of sessions of the other participants, we did not use the last three of the 15 sessions of subject-05 or nine further sessions of subject-02. We mapped the recorded stimulus onsets to the sample clock of the EEG stream and took each epoch as 500 contiguous EEG samples at the native rate. No waveform interpolation, compression or temporal resampling was applied. Every session yielded \EEGTimingEpochsPerSession{} epochs, and each paired EEG--fNIRS session retained 300 one-to-one stimulus ID matches.

In \EEGTimingShortenedSessions{} sessions, the stimulus program stored a frame-rate estimate of 118 while the display operated close to 120 Hz. Those trials lasted 236 stimulus frames and 236 rest frames, so each image was shown for about \EEGTimingShortenedStimulusDuration{} s instead of 2 s. About the last \EEGTimingShortenedEpochRestSamples{} samples of the 500-sample EEG window therefore fell after the image had disappeared. We cut the epochs of all sessions by the same rule, without correcting individual participants.

\subsection{EEG model, training and architecture comparison}\label{secS:eeg}

\begin{figure}[tbp]
\centering
\includegraphics{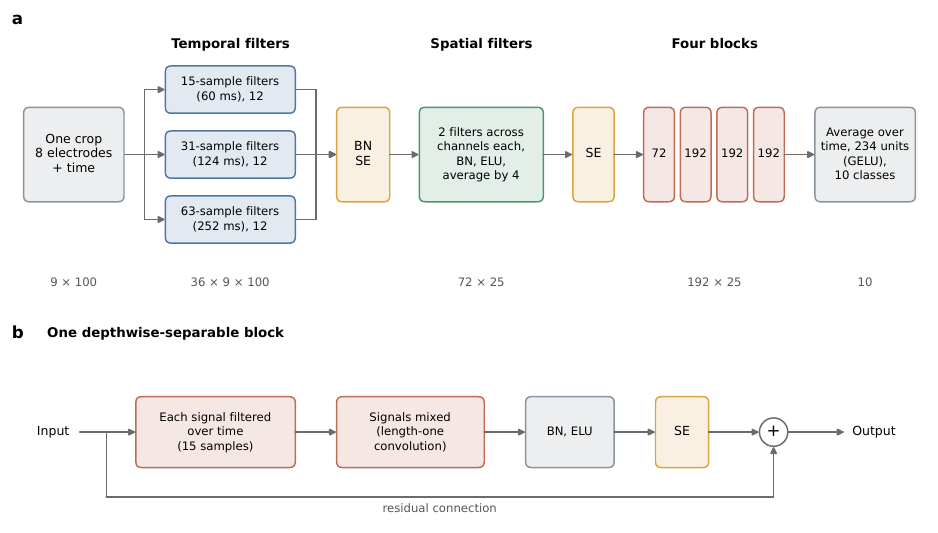}
\caption{\label{figS:network}\textbf{Architecture of MultiScaleEEGNet.}
\textbf{a,} The network from one 0.4 s crop of a trial to the ten class probabilities. Numbers under each stage give its output as signals $\times$ time points. The three temporal filter lengths act in parallel on the same input. \textbf{b,} One of the four depthwise-separable blocks; $+$ marks the addition of the block's input, which passes through a convolution of length one where the number of signals changes (second block). SE, squeeze-and-excitation gate; BN, batch normalisation; ELU and GELU, exponential and Gaussian error linear units. Dropout layers are not drawn (Table~\ref{tabS:eeg_profile}).}
\end{figure}

\emph{Network.} The EEG decoder of the main text is MultiScaleEEGNet (Fig.~\ref{figS:network}), which expands on EEGNet~\cite{lawhernEEGNetCompact2018}. EEGNet filters the signal in time with one set of convolutions, combines the electrodes with a spatial filter for each temporal filter, applies one depthwise-separable convolution and classifies. MultiScaleEEGNet keeps this order and changes three parts.

First, we introduce an initial temporal filter as a first step, with three filter lengths, applied in parallel, with 12 filters each: 15, 31 and 63 samples, i.e. 60, 124 and 252 ms at 250 Hz. Short filters can follow fast signals and long ones slower rhythms, and the network learns how to use both. The 36 filtered signals are batch-normalised. For each of them, two spatial filters then combine the nine input channels (eight aligned electrodes and the time since image onset), which gives 72 signals. After batch normalisation and an exponential linear unit (ELU), averaging over every four samples shortens a crop from 100 to 25 time points.

Second, four depthwise-separable blocks replace the single one of EEGNet (Fig.~\ref{figS:network}b). Each block filters every signal over time with its own 15-sample kernel, which spans 240 ms after the averaging, and then mixes the signals with a convolution of length one. The input of each block is added to its output (residual connection), which makes a deeper network easier to train. The first block keeps 72 signals and the other three have 192.

Third, squeeze-and-excitation gates follow the temporal filters, the spatial filters and the mixing step of every block. A gate averages each signal over time and passes the averages through two small linear layers, which return a weight between 0 and 1 for each signal. Multiplying the signals by these weights lets the network emphasise some of them over others in each crop.

The output of the last block is averaged over time, normalised, and classified by a hidden layer of 234 units with a Gaussian error linear unit (GELU) and an output layer with one value per class. The network has \ArchitectureParamsMIL{} trainable parameters. Table~\ref{tabS:eeg_profile} lists the regularisation and training settings.

\emph{Training.} The network was trained with multiple-instance learning (MIL). In MIL, a weakly supervised machine learning approach, the label belongs to a group of samples (a bag) and not to each sample. Here a bag is one trial and its samples are several short crops of that trial. The loss is computed on the combined output of the crops, so the network is not required to recognise the image from every crop alone.

The decoder trained for a fixed 40 epochs in every fold, kept the final exponentially averaged weights and scored the test session once. Its validation session served only to temperature-scale the EEG probabilities for fusion. The comparison models under the single-crop profile were chosen differently. Before the test, we restored the checkpoint with the minimum trial-level negative log-likelihood (NLL) on the validation session. Sessions were recorded two to four per day, so every held-out session of the 12-session participants had sessions of the same day in training. %

\emph{Training objective.} For trial $i$ with crops $j=1,\dots,J$, let $p_{ij}(c)$ be the network's probability of class $c$ for crop $j$. The trial score is the mean log-probability over crops. Its renormalised exponential, i.e. the normalised geometric mean of the crop probabilities, is the trial probability:
\begin{equation}
s_i(c)=\frac{1}{J}\sum_{j=1}^{J}\log p_{ij}(c),\qquad q_i(c)=\frac{\exp s_i(c)}{\sum_{c'}\exp s_i(c')} .
\end{equation}
The loss is the cross-entropy between $q_i$ and the label-smoothed target, averaged over the 60 trials of a batch, with $J=5$. Under mixup it is the sum of the losses for the labels of the two mixed trials, weighted by $\lambda$ and $1-\lambda$. At test, the predicted class maximises $s_i(c)$ over the $J=81$ crops of the trial.

\begin{table}[tbp]
\renewcommand{\baselinestretch}{1}\small
\caption{\label{tabS:eeg_profile}\textbf{EEG preprocessing and training profiles.} MIL trained the decoder; the single-crop profile trained the comparison models, EEGNetv4 with its own layers (Section~\ref{secS:eeg}). Every setting fitted to data used training sessions only.}
\footnotesize
\begin{ruledtabular}
\begin{tabular}{lp{5.6cm}p{5.0cm}}
Stage & MIL (main) & Single-crop (comparison) \\
\hline
Input and filter & 500 native samples (2 s) per trial, cut after a fourth-order 2--30 Hz forward--backward Butterworth band-pass of the continuous recording; a time-since-onset channel added & 500 native samples per trial, each trial band-passed with the same filter \\
Fold preprocessing & \multicolumn{2}{p{10.8cm}}{Euclidean alignment and channel-wise z-score fitted on training sessions and applied unchanged to validation and test sessions} \\
Crops & 100 samples; five per trial in every batch from a stride-25 grid; test crops every 5 samples (81 per trial) & 100 samples, stride 25; 17 deterministic crops per trial for validation and test \\
Augmentation & \multicolumn{2}{p{10.8cm}}{Temporal jitter up to 16 samples; channel-dropout probability 0.10; Gaussian-noise standard deviation 0.10; under MIL the time channel was exempt from dropout, noise and mixup} \\
Temporal stem & \multicolumn{2}{p{10.8cm}}{Parallel kernels of 15, 31 and 63 samples; 12 filters per branch ($F_1=36$)} \\
Spatial and residual trunk & $D=2$, $(1,4)$ average pooling; four residual depthwise-separable blocks with 15-sample kernels; $F_2=192$ & As MIL, with five blocks and $F_2=128$ \\
Classifier and regularisation & Squeeze-and-excitation gates; dropout 0.30 (0.15 before the classifier); stochastic depth 0 to 0.18; 234-unit hidden layer & As MIL, with a 156-unit hidden layer \\
Training objective & Loss on each trial's mean crop log-probability; label smoothing 0.05; mixup of whole trials, $\lambda\sim\mathrm{Beta}(0.35,0.35)$ folded to $\lambda\ge0.5$ & Loss on every crop; inverse-frequency class weights; label smoothing 0.05; focal exponent $\gamma=1.5$; mixup of crops \\
Optimiser and schedule & \multicolumn{2}{p{10.8cm}}{AdamW; learning rate $5\times10^{-3}$; weight decay $2.5\times10^{-2}$ on weight tensors; 300 crops per batch; 10-epoch linear warm-up and cosine decay; gradient-norm clipping at 5; exponential moving average of the weights with maximum decay 0.999} \\
Stopping and selection & Fixed 40 epochs; final averaged weights; no validation-based choice & At most 65 epochs; patience 35; checkpoint by minimum trial-level validation NLL \\
\end{tabular}
\end{ruledtabular}
\end{table}

The architecture comparison tested the decoder against the EEGNetv4 implementation used by Guenther et al.~\cite{guentherImageClassificationReconstruction2024}. EEGNetv4 used $F_1=64$, depth multiplier $D=2$, a temporal kernel of 64 samples, max pooling and dropout of 0.25. It was trained with the single-crop profile of Table~\ref{tabS:eeg_profile}, which had been tuned for MultiScaleEEGNet on subject-01. All models used the same cyclic 10+1+1 session folds, fold preprocessing and training seeds 42, 43 and 44. The comparison did not use the reference pipeline's whole-trial input or its selection of the checkpoint with the highest validation accuracy. Each participant's accuracy was calculated for each seed and then averaged over seeds; trials were not pooled across repeated fits. Both single-crop models were trained for at most 65 epochs and had not converged. \EEGCapEEGNetRan{} of the 216 EEGNetv4 fits and \EEGCapMultiScaleRan{} of the 216 MultiScaleEEGNet fits ran to this cap, so longer training could have raised both. The decoder's advantage over EEGNetv4 hardly depended on the training seed: its mean was \ArchitectureSeedMeanDeltaRangePP{} percentage points across the three seeds. It was positive for every participant and seed (smallest of the 18 differences, \ArchitectureSmallestSeedDeltaPP{} percentage points).

\emph{Linear baseline.} To see how much a simple linear readout could recover, we trained a shrinkage linear discriminant (Ledoit--Wolf) on the means of 40 ms bins over the whole 0--2 s trial (8 channels by 50 bins). It used the trial-wise filter and fold preprocessing of the single-crop models, in the same 12 cyclic folds. It has no training seed and no setting chosen on the validation session. It reached \EEGLinearBaselineAccuracy{}, above chance but below EEGNetv4 in every participant (Section~\ref{secS:eeg_results}).

\emph{Model variants.} Table~\ref{tabS:eeg_variants} compares the decoder with six other combinations of network and training on the same folds and seeds. The single-crop profile of Table~\ref{tabS:eeg_profile} trained three networks: MultiScaleEEGNet (four blocks), a five-block version of MultiScaleEEGNet and EEGNetv4. MIL training was also applied to EEGNetv4 and to a hybrid network. The hybrid network is adapted from the hybrid local--global network of Xue et al.~\cite{xueHybridLocalglobalNeural2024}, which extracts local features with temporal convolutions and integrates them over time with one Transformer encoder layer. The adapted network mixes the eight electrodes into 32 learned channels, adds a squeeze-and-excitation block, shortens the time axis with a linear layer and classifies with two hidden layers of 128 and 64 units. The hybrid network was also trained with its own recipe, developed on these recordings and different from that of the cited paper. The recipe uses whole trials at half the sampling rate, segmentation-and-reconstruction augmentation~\cite{songEEGConformerConvolutional2023} and a focal loss. Training ran for up to 400 epochs and stopped once the validation loss had not improved for 25 epochs, but not before epoch 80. We kept the exponentially averaged weights with the lowest loss on the validation session and re-estimated their batch-normalisation statistics on the training trials.

All variants were also trained on trials cut 0--2.8 s after image onset, the window of that recipe. This is a sensitivity analysis, and the 2 s window, fixed beforehand, remains primary.

\emph{Electrode occlusion maps and transfer between participants.} An occlusion map or pattern~\cite{zeilerVisualizingUnderstanding2014} shows how much a trained decoder depends on each electrode. Each fold model of the architecture comparison scored its held-out session again with the aligned and standardised channel of one electrode set to zero, i.e. replaced by its training mean. A participant's map is the mean loss of accuracy over fold models, 36 for each of the six 12-session participants. Channel dropout had set channels to zero at random during training, so these inputs were not new to the models. Alignment mixes the eight signals, so an aligned channel is a mixture in which its own electrode carries the largest weight. For subject-02 and subject-03, the decoder was trained on their six sessions in cyclic 4+1+1 folds with the same three seeds, giving 18 models each. Two maps were compared by their Pearson correlation over the eight electrodes. The maps of the other three networks came from their fold models in the same way.

For transfer, every fold model of one participant scored all sessions of another. Those sessions were aligned with a Euclidean alignment fitted on the tested participant's own trials without labels, and standardised with the statistics of the model's training sessions.

\subsection{fNIRS pipelines and controls}\label{secS:fnirs}

\emph{Shared steps.} For each fold, feature means and standard deviations were estimated from the training sessions only and applied unchanged to training, validation and test trials. The flat-window representation, used for the timing and channel controls, took the filtered signal samples of a fixed window after onset ($[0,4]$ s unless stated), subtracted the mean of $[-2,0]$ s and joined them into one feature vector per trial. Flat-window features were reduced by 128-component principal component analysis (PCA) fitted on training trials and classified by a linear support vector machine (SVM) with $C=0.5$. Sigmoid probability calibration used threefold internal cross-validation within the training trials. The band-pass filter was fourth order.

\emph{Channels.} Measurements were matched across sessions by stable source and detector labels rather than numerical indices. The low-density montage was identical in every session.

\emph{Low-density trial-wise regression.} Least-squares-all (LSA) regression fitted one regressor per trial to each preprocessed chromophore--channel trace, with the haemodynamic response function (response delay 6 s, which places the peak at about 5 s; undershoot delay 16 s). The result is one coefficient per chromophore--channel for each trial. These 44 values enter the classifier directly, whereas when using a flat-window approach, the features are reduced to 128 principal components. The design matrix depends on stimulus onsets but not on labels, so fitting it to every session, test sessions included, exposes no test labels. Each trial coefficient is estimated jointly with every other trial of the session, so LSA is an offline estimate.

Images followed one another every 4 s, faster than the haemodynamic response decays, so the regressors of neighbouring trials overlap. Adjacent regressors correlated at \NIRxLSAAdjacentR{}, and the session designs had condition numbers of \NIRxLSAConditionRange{}. The median variance inflation factor was \NIRxLSAVIFMedian{} (1 for uncorrelated regressors).

\emph{Ridge-regularised LSA (primary).} The haemodynamic response overlap from adjacent images makes unregularised coefficients noisy. The primary low-density estimate therefore solved the same LSA design with a ridge penalty $\lambda=r\,\mathrm{tr}(X^{\top}X)/p$ on the trial columns only, so that the polynomial drift terms stayed unpenalised. The candidate settings were fixed before the analysis, which was run once: $r\in\{0.001, 0.01, 0.1, 1, 10, 100\}$, a response-delay parameter of 5, 6 or 7 s for the double-gamma function and SVM $C\in\{0.1, 0.5, 2\}$. In each fold, every combination was fitted on the training sessions and scored on the validation session. We chose the combination with the highest validation accuracy. Ties were resolved by the lower validation NLL, then in favour of the 6 s delay, $C=0.5$ and the larger $r$. The test session was evaluated once with this choice. The same choice was used, without reselection, to decode the preceding and the next image. The validation session chose $C=0.1$ in \NIRxRidgeCPointOneFolds{} and the 6 s delay in \NIRxRidgePeakSixFolds{}.

\emph{Low-density controls.} These controls ask when image information appears in the signal and whether it could come from the scalp. The temporal controls applied the flat-window pipeline to windows ending at 1 to 8 s and to four 2 s bins, $[0,2]$, $[2,4]$, $[4,6]$ and $[6,8]$ s. Each was classified once for the current and once for the preceding label. Preceding labels never crossed a session boundary, and the first trial of every session was excluded from both targets. Because sequences were unconstrained random orders, chance for the preceding label is also 10\%.

The channel controls compared three channel sets: the eight short channels alone, long and short channels together, and long channels after short-channel regression. Each was tested with the flat $[0,4]$ s window, the flat $[0,8]$ s window and unregularised LSA. For each chromophore, short-channel regression removes from every long channel an intercept and a short-channel signal, either the mean over short channels or that of the short channel at the same source. Chromophore controls used oxygenated (HbO) or deoxygenated haemoglobin (HbR) alone.

\emph{Measured signal.} For main Fig.~4d and Fig.~\ref{figS:optical}, we converted the raw intensities of each channel to concentration changes by the modified Beer--Lambert law. The conversion used Prahl's extinction coefficients~\cite{prahlTabulatedMolarExtinction1999}, a differential path-length factor of 6 and the channel's source--detector distance. The decoders instead read the values that Aurora computed online. The two agreed closely for HbO ($r\ge\NIRxMBLLHbOMinR{}$ in every long channel and session); for HbR, the median $r$ was \NIRxMBLLHbRMedianRange{} across participants. Relative to our conversion, Aurora's HbO grew with the channel's distance, as expected if one distance is assumed for all channels. Per-feature standardisation removes such scale differences before decoding.

The converted traces were band-passed as for decoding, cut from $-2$ to 12 s around every onset with a complete epoch and referenced to their mean over the 2 s before onset. The class-specific amplitude measures how much the mean responses to the ten classes differ from one another. For each channel, it is the root mean square over classes of the class mean minus the mean of the class means, then averaged over the 22 long channels. Noise alone makes this amplitude larger than zero. We therefore estimated its floor by repeating the calculation 200 times with the labels permuted within each session. We compared the mean class-specific amplitude over 4 to 8 s after onset with the same mean of each permutation. Main Fig.~4d shows the amplitude at each time point over the 95th percentile of the 200 permutations at that time.

Pre-onset noise is the standard deviation over trials of the mean over the 2 s before onset, before referencing, averaged over the long channels. The scalp coupling index of a channel is the correlation between its 760 and 850 nm intensities after a 0.5 to 2.5 Hz band-pass, which keeps the cardiac pulsation~\cite{polloniniAuditoryCortexActivation2014}.

\subsection{Nominal cortical coverage of the low-density montage}\label{secS:nirx_coverage}

NIRSite, the manufacturer's montage software, exports each channel's scalp position and its projection onto the ICBM-152 cortex in MNI coordinates. Both are given in the source data. Table~\ref{tabS:nirx_coverage} labels each long channel's projected point with the AAL atlas \cite{tzourioMazoyerAAL2002}. Of the \NIRxLongChannels{} long channels, \NIRxCorticalOccipitalChannels{} fall on occipital cortex, from calcarine and lingual cortex medially to the superior, middle and inferior occipital gyri laterally. The other \NIRxCerebellarChannelsWord{}, S2--D3 and S8--D6 at the inferior edge, fall on the cerebellum. These labels describe the template montage only. They do not account for individual anatomy or cap placement, and they do not model photon sensitivity, i.e. which tissue the detected light has sampled.

\begin{table}[tbp]
\caption{\label{tabS:nirx_coverage}\textbf{Nominal AAL region of each long channel of the low-density montage.} Points are NIRSite's projections of the channel positions onto the ICBM-152 cortex. Share is the percentage of labelled AAL voxels within \NIRxAALRadiusMM{}~mm of the point that belong to the primary region; the last column gives the next most frequent region. L and R denote hemisphere.}
\begin{ruledtabular}
\begin{tabular}{lclcl}
Channel & S--D (mm) & Primary AAL region & Share (\%) & Second region \\
\hline
S1--D1 & 37.3 & middle occipital gyrus (L) & 100 & -- \\
S1--D2 & 21.4 & middle occipital gyrus (L) & 100 & -- \\
S2--D1 & 41.1 & inferior occipital gyrus (L) & 61 & fusiform gyrus (L) \\
S2--D3 & 32.7 & cerebellum crus II (L) & 56 & cerebellum crus I (L) \\
S3--D1 & 31.2 & middle occipital gyrus (L) & 100 & -- \\
S3--D2 & 33.2 & middle occipital gyrus (L) & 86 & superior occipital gyrus (L) \\
S3--D3 & 40.3 & inferior occipital gyrus (L) & 53 & middle occipital gyrus (L) \\
S3--D4 & 31.3 & middle occipital gyrus (L) & 54 & superior occipital gyrus (L) \\
S4--D2 & 41.5 & superior occipital gyrus (L) & 90 & cuneus (L) \\
S4--D4 & 40.0 & cuneus (L) & 87 & superior occipital gyrus (L) \\
S4--D5 & 43.6 & superior occipital gyrus (R) & 57 & cuneus (R) \\
S5--D3 & 29.8 & lingual gyrus (L) & 54 & inferior occipital gyrus (L) \\
S5--D4 & 40.0 & calcarine cortex (L) & 92 & calcarine cortex (R) \\
S5--D6 & 30.1 & lingual gyrus (R) & 92 & inferior occipital gyrus (R) \\
S6--D4 & 31.6 & cuneus (R) & 62 & calcarine cortex (R) \\
S6--D5 & 34.1 & superior occipital gyrus (R) & 55 & middle occipital gyrus (R) \\
S6--D6 & 40.4 & inferior occipital gyrus (R) & 50 & lingual gyrus (R) \\
S6--D7 & 31.5 & middle occipital gyrus (R) & 71 & inferior occipital gyrus (R) \\
S7--D5 & 19.9 & middle occipital gyrus (R) & 100 & angular gyrus (R) \\
S7--D7 & 37.6 & middle occipital gyrus (R) & 100 & -- \\
S8--D6 & 33.0 & cerebellum crus I (R) & 69 & cerebellum crus II (R) \\
S8--D7 & 41.3 & inferior occipital gyrus (R) & 93 & lingual gyrus (R) \\
\end{tabular}
\end{ruledtabular}
\end{table}

\subsection{Decision-level fusion}\label{secS:fusion_rules}

For each paired trial, the EEG and fNIRS classifiers produced probability vectors over the ten classes. EEG probabilities were first temperature-scaled with a single factor $T\in[0.1,10]$ fitted to minimise validation NLL, and fNIRS probabilities came from the sigmoid-calibrated SVM. Late probability fusion used
\begin{equation}
s_c(\alpha) = \alpha\log p_{\mathrm{EEG},c} + (1-\alpha)\log p_{\mathrm{fNIRS},c},
\end{equation}
where $\alpha$ is the EEG weight and the predicted label is the class with the largest fused score. The endpoints $\alpha=0$ and $\alpha=1$ reproduce fNIRS-only and EEG-only prediction, respectively. In each fold, the primary rule tried $\alpha$ from 0 to 1 in steps of 0.05 and chose the value with the highest validation accuracy. Ties were resolved towards 0.5 (chosen values \NIRxValAlphaRange{}). We adopted this rule after comparing it on held-out sessions with equal weights ($\alpha=0.5$) and with a validation-anchored rule that mixed EEG with an entropy-weighted average of the two modalities. The choice was therefore not prespecified. Combining classifier outputs rather than raw features lets each modality keep a model suited to its own time scale \cite{kittlerCombiningClassifiers1998}.

The fNIRS validation session chose the ridge settings of the low-density estimate (Section~\ref{secS:fnirs}) and, with the EEG validation session, the fusion weights.

\subsection{Statistical details}\label{secS:statistics}

Session-level contrasts used two-sided exact sign-flip tests over held-out sessions and percentile bootstrap intervals with 10,000 resamples. The architecture comparison used participants as the unit, with a hierarchical participant, seed and session bootstrap. The EEG learning curves also used participants as the unit, with a participant bootstrap of the group means, as did the tests of the mean fusion gain and of own against transfer accuracy. Percentile bootstrap intervals over six held-out sessions are descriptive and can be too narrow. No correction was applied to the per-participant results, which the main text reports per participant.

The analysis of shared errors asks whether two participants make the same mistakes more often than their separate prediction biases would produce. The measure is the correlation between the error cells of their confusion matrices. Its bootstrap intervals resampled held-out sessions jointly, paired across the two participants, and recomputed the pooled matrices (2,000 resamples).

The bias-only null for these correlations kept each participant's correct trials and the number of errors for each true class. It redrew those errors over the wrong classes from a quasi-independence fit to that participant's off-diagonal counts, which preserves how often each class is predicted in error. Each simulated classifier thus keeps its own prediction biases, while the two participants' errors are otherwise independent. The null came from 10,000 draws, and the one-sided $P$ is the share of draws at or above the observed correlation.

\section{Supplementary Results}

The Supplementary Results follow the order of the main Results. The fNIRS results come from the low-density cohort of seven participants (all but subject-02), recorded with the NIRx system. The primary trial estimate is the ridge-regularised LSA, called the GLM in the main text. We made the fNIRS analysis choices on the held-out sessions of subject-01, subject-03, subject-04 and subject-08. Subject-05, subject-06 and subject-07 were analysed afterwards with the same settings, and subject-06 and subject-07 were recorded only after these choices were fixed. Tables give participants by subject number.

\subsection{EEG: model variants, learning curves, time course, activation and occlusion maps}\label{secS:eeg_results}

\emph{Model comparison.}\label{secS:architecture}\label{secS:variants} We tested the difference in main Fig.~2a with an exact sign-flip test. If the two networks were equally accurate, each participant's difference could as well have had the opposite sign. The test therefore flips the signs in all $2^6$ combinations and counts how often the absolute mean is at least as large as observed. With six participants or sessions, the smallest attainable $P$ is 2/64, or 0.03125, and the difference reached it ($P=\MILArchSignFlipP{}$). The confidence interval in the main text comes from bootstrap resampling over participants, random training seeds and recording sessions. The MIL recipe was developed on subject-07's held-out sessions, so we repeated the comparison without this participant. The mean gain was almost the same (\MILArchWithoutTuningPP{} percentage points) and was positive in each of the other five.

The gain has two sources (Table~\ref{tabS:eeg_variants}), and the network contributes more than the training. With the same MIL training, MultiScaleEEGNet was \EEGVariantNetworkGainMILPP{} percentage points more accurate than EEGNetv4. MIL training in place of single crops added \EEGVariantTrainingGainDecoderPP{} points to MultiScaleEEGNet and a similar amount to EEGNetv4. This second share includes a difference in filtering, because the MIL profile filtered the continuous recording rather than each trial (Table~\ref{tabS:eeg_profile}). Both effects were positive in all six participants.

The five-block version and the hybrid network fell between EEGNetv4 and the decoder. The decoder was more accurate than every variant in at least four of the six participants, in both windows. The linear baseline reached \EEGLinearBaselineAccuracy{}, above chance but below EEGNetv4 in every participant. A linear readout of the averaged signal therefore recovers only part of the class information that the networks use. The decoder is also larger (\ArchitectureParamsMIL{} parameters) than the five-block version (\ArchitectureParamsMultiScale{}) and EEGNetv4 (\ArchitectureParamsEEGNet{}).

\begin{table}[tbp]
\caption{\label{tabS:eeg_variants}\textbf{EEG model variants.} Mean ten-class accuracy (\%) of the six 12-session participants over 12 held-out sessions and three training seeds, for trials cut 0--2 s (as in the main text) or 0--2.8 s after image onset. All models used the same folds; chance is 10\%. Rows 1, 2, 6 and 7 form a two-by-two comparison of network and training. The hybrid network's own recipe and the 0--2.8 s window are described in the Supplementary Methods. The last column gives the number of participants in whom the decoder was more accurate, for each window.}
\begin{ruledtabular}
\begin{tabular}{llccc}
Network & Training & 0--2 s & 0--2.8 s & MIL decoder higher \\
\hline
MultiScaleEEGNet & MIL (the decoder) & 67.6 & 70.9 & -- \\
MultiScaleEEGNet & Single crop & 65.1 & 66.8 & 6; 6 \\
Five-block version & Single crop & 65.3 & 66.8 & 6; 6 \\
Hybrid network & Its own recipe & 65.8 & 69.3 & 4; 4 \\
Hybrid network & MIL & 65.4 & 68.1 & 5; 6 \\
EEGNetv4 & Single crop & 60.1 & 59.8 & 6; 6 \\
EEGNetv4 & MIL & 62.4 & 63.6 & 6; 6
\end{tabular}
\end{ruledtabular}
\end{table}

\emph{Sequence reuse.}\label{secS:sequence} The EEG architecture cohort saw the images in the same order in every session, which a decoder could in principle exploit. As a control, subject-04 was also recorded in 12 sessions that each had their own order and different from all other sessions (seeds 3--14). This test allowed us to establish that the repeated sequences did not provide any classification advantage. With the first seven sessions of each kind, the decoder (training seed 42) reached \MILSequenceRepeatedSevenAccuracy{} on repeated and \MILSequenceSpecificSevenAccuracy{} on session-specific sequences. With all 12 sessions of each kind, a sensitivity analysis, it reached \MILSequenceRepeatedTwelveAccuracy{} and \MILSequenceSpecificTwelveAccuracy{}. %

\begin{figure}[tbp]
\centering
\includegraphics{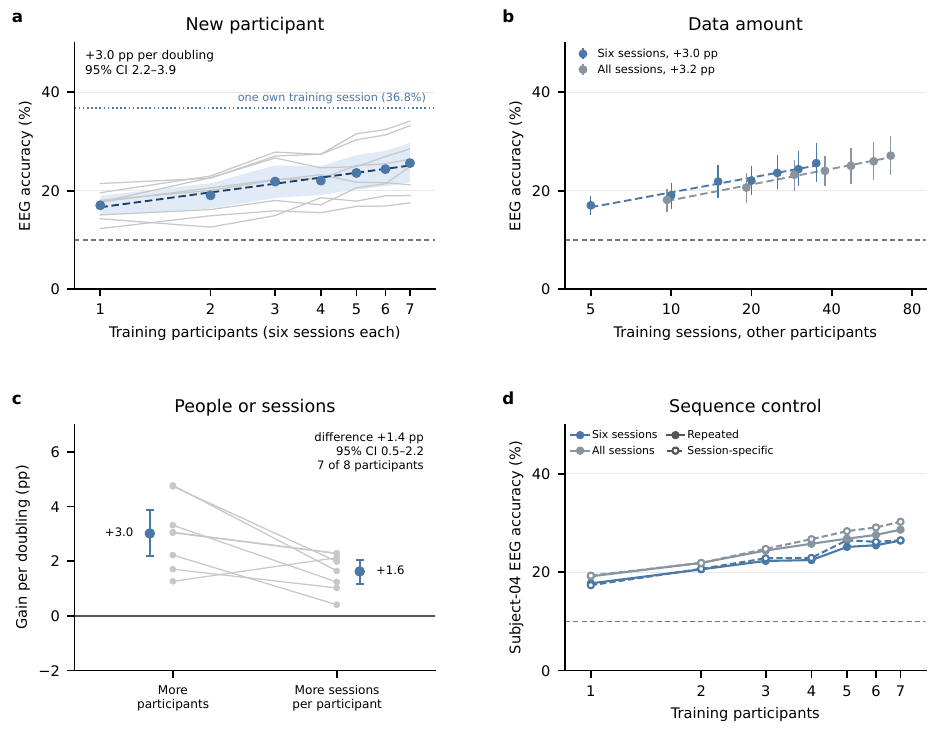}
\caption{\label{figS:learning}\textbf{EEG learning curves across participants.}
\textbf{a,} Accuracy on a held-out participant against the number of other participants used for training, six sessions each (eight participants, grey lines). The dark dashed line is a straight-line fit on the logarithmic axis, whose slope is the gain per doubling. The dotted line is the accuracy of the same eight participants with one training session of their own. \textbf{b,} The same accuracy against the number of training sessions from other participants, with six sessions (blue) or all sessions (grey) per training participant; dashed lines are fits against $\log_2$ of the session count, with slopes per doubling in the legend. \textbf{c,} Gain per doubling of training sessions from adding participants (six sessions each, as in a) or adding sessions of the same participants; grey lines are held-out participants. \textbf{d,} Subject-04 accuracy on its repeated-sequence (solid lines) and session-specific-sequence (dashed lines, open markers) sessions for both variants. In a to c, points are means over the eight held-out participants with participant-bootstrap 95\% CIs; in a, b and d, the horizontal dashed line denotes 10\% chance.}
\end{figure}

\emph{Learning curves.}\label{secS:learning} The learning curves of main Fig.~2b and Fig.~\ref{figS:learning}a used the MIL profile and training seed 42. Within participants, the first $N$ sessions ($N=3$--12, or 3--6 for subject-02 and subject-03) were split cyclically into $N-2$ training, one validation and one test session. Subject-04's accuracy fell from one to two training sessions, but the gain per doubling in the main text (\EEGLearningWithinSlope{}) does not depend on this first point. Starting the fit at two or three training sessions gave \EEGLearningWithinFromTwoSlopePP{} and \EEGLearningWithinFromThreeSlopePP{}.

Across participants, each of the eight EEG participants was held out in turn, and all their sessions were tested. Alignment and standardisation were fitted on the training participants' sessions. For each number $M$ of training participants (1--7), up to five combinations of the other seven were drawn at random. Each training participant contributed six randomly chosen sessions (all six for subject-02 and subject-03) or, in a second variant with the same combinations, all their sessions. The latest session of each training participant served for validation. Accuracy was averaged over combinations for each held-out participant. The confidence intervals of the group means come from a participant bootstrap with 10,000 resamples. Slopes were least-squares fits of the group means against $\log_2$ of the number of training sessions or participants.

It helped more to add participants than to add sessions of the same participants (Fig.~\ref{figS:learning}b,c). For the same increase in training sessions, adding participants raised accuracy by \EEGLearningNewSlope{} per doubling and adding sessions raised accuracy by \EEGLearningSessionsSlope{}. The difference was positive in \EEGLearningPeopleMinusSessionsCount{} held-out participants. This analysis also allowed a second test of sequence reuse. Subject-04's 12 session-specific-sequence sessions were tested but never used for training. A model trained on participants who shared the repeated sequence could exploit signals tied to that sequence only on subject-04's repeated-sequence sessions. However, accuracy on the two kinds of session differed by at most \EEGLearningControlMaxAbsPP{} percentage points, in either direction (Fig.~\ref{figS:learning}d).

\emph{Time course.}\label{secS:time_course} To find when class information appears in the EEG, we trained a shrinkage linear discriminant (Ledoit--Wolf) on each 100 ms window of the epoch (8 channels by 25 samples, in 20 ms steps) and tested it on the held-out session. It used the 12 cyclic session folds of the architecture comparison, with preprocessing fitted on the training sessions. Onset was the centre of the first of three consecutive windows in which accuracy exceeded 10\% chance (one-sided binomial $P<0.001$ over the 3,600 held-out trials).

The zero-phase band-pass of the primary pipeline spreads later activity backwards in time~\cite{vanDrielHighpassFiltering2021}. We therefore repeated the analysis with the same band-pass applied forward only, after subtracting each trial's first sample, so that information cannot move earlier. With this causal filter, onset fell in windows centred \EEGCausalOnsetRange{} after image onset in all six participants. Unfiltered data gave nearly the same range (\EEGRawOnsetRange{}) in the five participants with a detected onset. The zero-phase filter gave earlier onsets (\EEGZeroPhaseOnsetRange{}), as expected if it spreads later activity backwards.

\emph{Pseudo-trial control.} Time-resolved studies usually average trials before decoding. To compare with this approach, we averaged the trials of each class into pseudo-trials, as in Ref.~\cite{xieVisualCategoryRepresentations2022}. There were three per class from the training sessions and one from the held-out session or, pooling all 12 sessions, four per class with one held out. Every pair of classes was decoded by a linear support vector machine at each 10 ms bin, and the 45 pairwise accuracies (chance 50\%) were averaged over 100 random assignments of trials. Group onset was the start of the first cluster of bins above chance in a one-sided sign-permutation test across the six participants. The cluster-forming threshold was $P<0.05$ (with six participants the smallest attainable $P$ is 1/64), and clusters were corrected at $P<0.05$. Intervals came from 1,000 participant bootstrap resamples.

With the causal filter, the group onset was \EEGPseudoCausalOnset{} under both cross-validation schemes. With the zero-phase filter it was \EEGPseudoZeroPhaseOnsetRange{}. Accuracy peaked at \EEGPseudoPeakRange{}, as in the single-trial analysis. Without filtering, the pairwise classifiers failed in all but one participant at the fixed $C=1$, so that version is not interpreted. Both onsets are later than in high-density MEG. There, MEG responses discriminated individual images from about 50 ms, and category distinctions peaked at about 120 to 160 ms~\cite{cichyResolvingObjectRecognition2014}. Because the pseudo-trial decoding gave a similar onset, the delay does not come from decoding single trials. It more likely reflects the eight posterior electrodes, the delay of the causal filter and saccades made under free viewing.

\emph{Activation maps.}\label{secS:patterns} An occlusion map shows where a decoder looks. An activation map (a.k.a. activation pattern~\cite{haufeInterpretationWeightVectors2014}) shows what it reads there. For each fold model, we took the 300 trials of its held-out session as given to the decoder, i.e. aligned and standardised. We also took the decoder's output for each trial, the mean log-probability of each class over the trial's crops. The map of a class is the covariance over trials between this output and each channel and sample of the input. Maps were averaged over fold models and over 20 ms, and compared by Pearson correlation over classes, channels and the 2 s of the trial. For every map of this paper, the similarity of two participants is the mean correlation between the map of the odd or even folds of one and that of the odd or even folds of the other. This makes it comparable with the correlation between the two halves of one participant.

\begin{figure}[tbp]
\linespread{1}\selectfont
\centering
\includegraphics{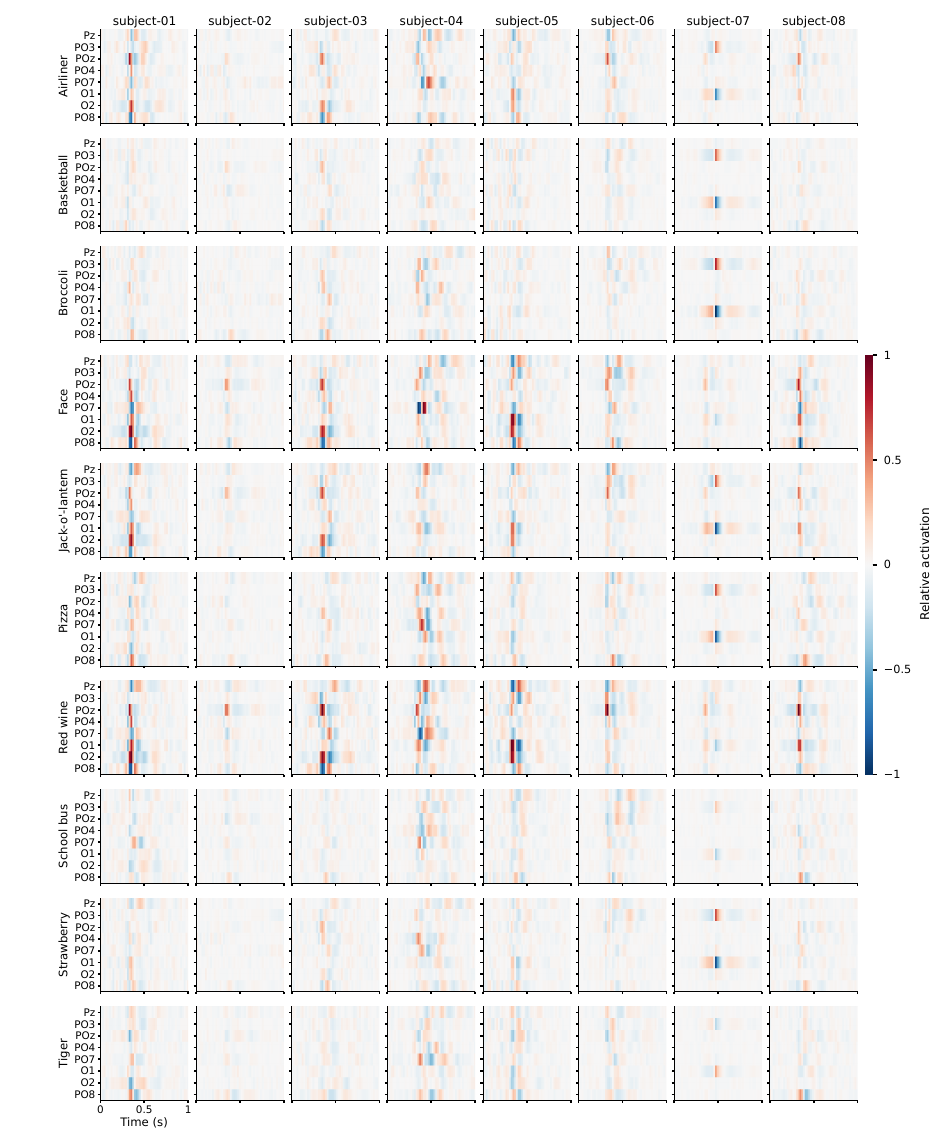}
\caption{\label{figS:eeg_patterns}\textbf{Activation maps of the decoder for every class and participant.}
Covariance between the decoder's input and its output for each class (rows) in each participant (columns), by channel and time in the first second after image onset, relative to the participant's largest absolute value. Red means that a higher signal went with a higher output for the class. Channels are those given to the decoder after alignment and are named by their main electrode.}
\end{figure}

Main Fig.~3a shows the strength of the maps in the first second, which held more than 85\% of the squared map in seven participants. Fig.~\ref{figS:eeg_patterns} shows every class. The maps of odd and even folds, whose held-out sessions differ, correlated at $r$ of \EEGPatternSplitHalfSixRange{} in six participants and at \EEGPatternSplitHalfLowPair{} in subject-02 and subject-07, whose patterns were therefore not reproducible. In the six, the map was strongest \EEGPatternPeakRange{} after onset, whereas that of subject-07 peaked at \EEGPatternPeakSeven{}.

We compared the diagonal of main Fig.~3c with the other values by a two-sided exact sign-flip test with the participant as the unit. The difference was the accuracy of a participant's own decoder minus the mean accuracy of the decoders of the seven others. All eight differences were positive ($P=\EEGTransferOwnP{}$, the smallest value attainable with eight participants).

We then asked whether participants with similar maps decode each other better, as for fNIRS (Section~\ref{secS:lowdensity}). They did (main Fig.~3d). The measure is the correlation over the 28 pairs between map correlation and transfer accuracy, with a one-sided $P$ from all 40,320 re-labellings of the eight participants ($r=\EEGPatternTransferR{}$, $P\EEGPatternTransferP{}$). A single participant whose map resembles everyone's and who is decoded well by everyone could produce such a relation. This was not the explanation, because the relation held after one least-squares level per participant was subtracted from both measures ($r=\EEGPatternTransferLevelsR{}$, $P\EEGPatternTransferLevelsP{}$). It also held among the six 12-session participants alone, and it stayed positive when any one participant was left out. The mean evoked response to each class, which does not pass through the decoder, showed the same relation more weakly. We did not plan this analysis before seeing the data.

\begin{figure}[tbp]
\centering
\includegraphics{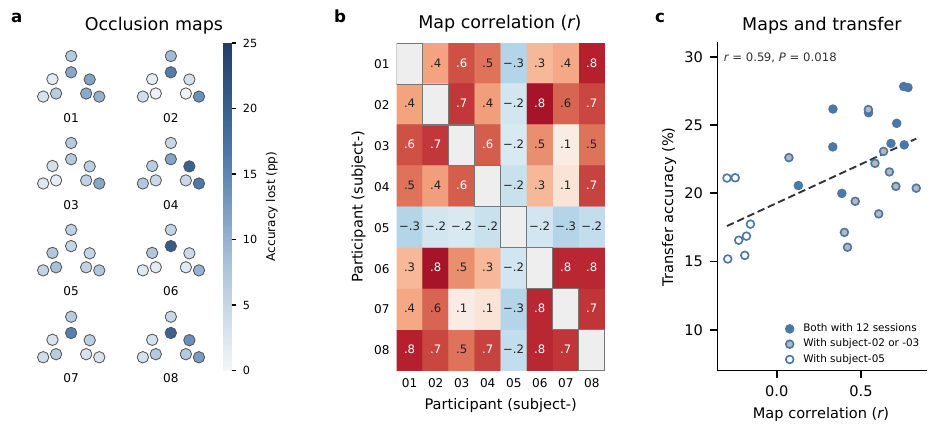}
\caption{\label{figS:eeg_occlusion}\textbf{Electrode occlusion maps of the decoder.}
\textbf{a,} Accuracy lost by each participant's decoder when one of the eight channels, after alignment and standardisation, was set to zero in the held-out session (participants labelled by subject number; mean of 36 models, or of 18 for subject-02 and subject-03, which had six sessions). Electrodes are drawn at their scalp positions seen from behind, as in main Fig.~1b: Pz at the top; PO3, POz and PO4 below it; PO7, O1, O2 and PO8 in the bottom row. \textbf{b,} Pearson correlation over the eight electrodes between the maps of two participants. \textbf{c,} Map correlation of each pair of participants against their transfer accuracy (main Fig.~3c), averaged over the two directions. Filled points are pairs of two 12-session participants, grey points include subject-02 or subject-03, and open points include subject-05. The dashed line is a straight-line fit over the 28 pairs, with their correlation and its permutation $P$.}
\end{figure}

\begin{figure}[tbp]
\centering
\includegraphics{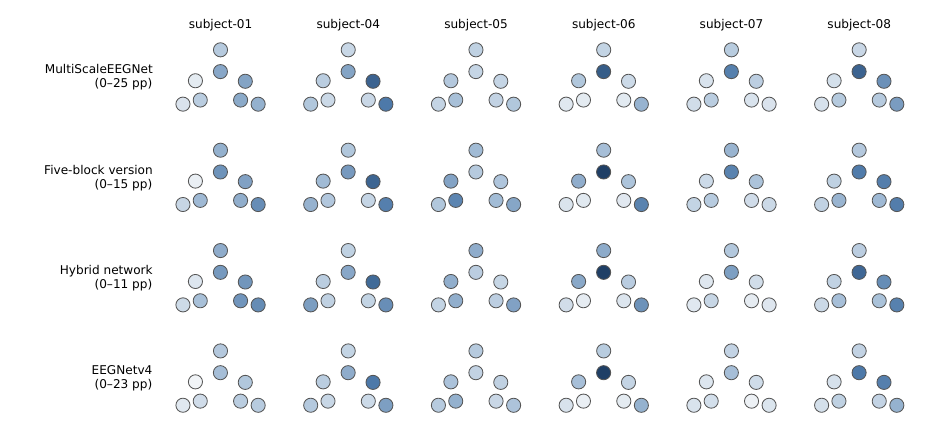}
\caption{\label{figS:eeg_sensitivity}\textbf{Electrode occlusion maps of four networks.}
Occlusion maps as in Fig.~\ref{figS:eeg_occlusion}a for four networks (rows) in the six 12-session participants (columns): the decoder, the five-block version and the hybrid network with its own recipe, and EEGNetv4 with single-crop training. Each row has its own colour scale, from zero to the largest loss given next to the row name, so compare patterns down a column and not colours across rows.}
\end{figure}

\emph{Electrode occlusion maps.}\label{secS:sensitivity} The decoder relied most on the midline and right parieto-occipital electrodes (Fig.~\ref{figS:eeg_occlusion}a). This loss shows how much the trained decoder depends on an electrode, not how much class information the electrode carries. Averaged over the six 12-session participants, the loss was largest at POz, PO4 and PO8 (\EEGMapTopLossesPP{} percentage points). Five of these six maps followed this pattern, whereas the map of subject-05 was nearly flat (Fig.~\ref{figS:eeg_occlusion}b). The maps describe a participant's recordings and not a particular model. Maps of the same participant agreed closely between training seeds and between the four networks of Fig.~\ref{figS:eeg_sensitivity} (mean $r=\EEGMapNetworkR{}$ between networks). A participant's map from one network was always closest to the same participant's map from another.

\subsection{Low-density fNIRS: controls and prediction structure}\label{secS:lowdensity}

\emph{Decoding accuracy.} We considered a participant above chance when the mean over its six held-out sessions exceeded 10\% in a one-sided exact sign-flip test ($P<0.05$). By this test six participants were above chance, including subject-07, which exceeded chance by only 2.6 points ($P=\NIRxChanceSubjectSevenP{}$); subject-05 was not ($P=\NIRxChanceSubjectFiveP{}$). A binomial test over the 1,800 trials of a participant, which separates accuracies from \NIRxBinomialThreshold{} upwards from chance~\cite{combrissonExceedingChanceLevel2015}, gives the same six participants.

Table~\ref{tabS:nirx_controls} collects the controls shown in main Fig.~4 and Fig.~\ref{figS:timing_background}: timing, representation, channels and the previous label. Its last row gives the same participants' six-session EEG accuracy. Table~\ref{tabS:nirx_estimation} reports the ridge-regularised estimate with its checks and repeats the channel controls on unregularised LSA and on the flat $[0,8]$ s window.

\begin{table}[tp]
\renewcommand{\baselinestretch}{1}\small
\caption{\label{tabS:nirx_controls}\textbf{Low-density timing, representation and channel controls.} Ten-class accuracy (\%) over each participant's six held-out sessions (columns, subject number); chance is 10\% for both the current and the preceding label, and the 2 s bins and the previous-label rows exclude each session's first trial. Difference rows give mean per-session differences with two-sided exact sign-flip $P$; a positive preceding$-$current difference means the preceding image is predicted better. The last row is the same participants' EEG accuracy on their six paired sessions.}
\scriptsize\renewcommand{\arraystretch}{0.9}\setlength{\tabcolsep}{2.5pt}
\begin{ruledtabular}
\begin{tabular}{lccccccc}
Analysis & 01 & 03 & 04 & 05 & 06 & 07 & 08 \\
\hline
\emph{Flat window ending at (current image)} & & & & & & & \\
\quad 1 s & 10.1 & 10.3 & 10.2 & 9.6 & 10.3 & 10.4 & 9.9 \\
\quad 2 s & 10.1 & 9.7 & 11.2 & 9.3 & 12.2 & 9.4 & 9.5 \\
\quad 3 s & 16.3 & 11.3 & 14.6 & 9.0 & 18.1 & 9.3 & 8.9 \\
\quad 4 s & 20.9 & 14.9 & 19.6 & 9.4 & 23.3 & 9.6 & 10.2 \\
\quad 5 s & 23.8 & 18.1 & 25.6 & 9.3 & 26.2 & 10.8 & 10.9 \\
\quad 6 s & 24.8 & 18.6 & 29.3 & 10.2 & 28.3 & 11.2 & 12.4 \\
\quad 7 s & 24.8 & 19.4 & 29.7 & 9.8 & 28.2 & 11.2 & 13.9 \\
\quad 8 s & 26.8 & 19.4 & 27.8 & 9.3 & 29.1 & 11.3 & 14.1 \\
\emph{Two-second bins, current image} & & & & & & & \\
\quad $[0,2]$ s & 10.0 & 10.4 & 11.3 & 8.9 & 12.4 & 9.3 & 9.9 \\
\quad $[2,4]$ s & 23.7 & 19.1 & 24.5 & 10.0 & 25.7 & 11.6 & 10.2 \\
\quad $[4,6]$ s & 25.0 & 19.3 & 27.9 & 9.5 & 30.0 & 10.7 & 14.8 \\
\quad $[6,8]$ s & 23.7 & 19.3 & 27.9 & 10.5 & 29.8 & 11.0 & 13.9 \\
\emph{Two-second bins, preceding image} & & & & & & & \\
\quad $[0,2]$ s & 26.3 & 19.2 & 28.9 & 11.6 & 26.3 & 12.3 & 13.6 \\
\quad $[2,4]$ s & 28.7 & 19.5 & 30.8 & 11.4 & 31.3 & 11.4 & 14.1 \\
\quad $[4,6]$ s & 22.2 & 19.2 & 23.5 & 10.8 & 26.6 & 10.9 & 12.2 \\
\quad $[6,8]$ s & 14.4 & 13.0 & 17.3 & 11.9 & 19.3 & 12.0 & 11.8 \\
\emph{Trial-wise regression} & & & & & & & \\
\quad Ridge-regularised LSA (primary) & 32.7 & 23.7 & 40.9 & 10.5 & 34.7 & 12.6 & 17.7 \\
\quad Unregularised LSA & 29.2 & 21.3 & 25.3 & 10.9 & 27.2 & 11.6 & 15.2 \\
\quad Ridge LSA $-$ flat $[0,8]$ s (pp) & $+5.8$ & $+4.2$ & $+13.2$ & $+1.2$ & $+5.7$ & $+1.3$ & $+3.6$ \\
\quad\quad exact sign-flip $P$ & 0.031 & 0.094 & 0.031 & 0.375 & 0.062 & 0.156 & 0.031 \\
\emph{Channel sets, flat $[0,4]$ s window} & & & & & & & \\
\quad Long channels (primary set) & 20.9 & 14.9 & 19.6 & 9.4 & 23.3 & 9.6 & 10.2 \\
\quad Short channels only & 10.6 & 9.7 & 10.6 & 10.6 & 9.6 & 8.7 & 9.7 \\
\quad Long and short channels & 19.8 & 13.0 & 14.9 & 9.9 & 18.8 & 10.2 & 10.3 \\
\quad Long, short channels regressed & 23.1 & 15.9 & 19.3 & 8.7 & 22.7 & 9.3 & 10.7 \\
\emph{Previous-label control (first trial excluded)} & & & & & & & \\
\quad Flat $[0,4]$ s, preceding image & 27.5 & 20.6 & 29.9 & 10.0 & 30.6 & 13.1 & 15.2 \\
\quad\quad preceding $-$ current (pp) & $+6.0$ & $+5.7$ & $+10.1$ & $+1.2$ & $+6.7$ & $+3.3$ & $+4.9$ \\
\quad\quad exact sign-flip $P$ & 0.031 & 0.062 & 0.031 & 0.406 & 0.031 & 0.031 & 0.031 \\
\quad Ridge-regularised LSA, preceding image & 11.8 & 10.8 & 14.4 & 10.0 & 15.7 & 9.1 & 11.6 \\
\quad\quad preceding $-$ current (pp) & $-21.0$ & $-13.0$ & $-26.6$ & $-0.5$ & $-19.1$ & $-3.5$ & $-6.1$ \\
\quad\quad exact sign-flip $P$ & 0.031 & 0.031 & 0.031 & 0.812 & 0.031 & 0.031 & 0.031 \\
\quad Unregularised LSA, preceding image & 11.5 & 9.8 & 13.5 & 9.0 & 16.3 & 10.5 & 10.0 \\
\quad\quad preceding $-$ current (pp) & $-17.1$ & $-11.8$ & $-11.6$ & $-2.0$ & $-10.6$ & $-0.9$ & $-5.4$ \\
\quad\quad exact sign-flip $P$ & 0.031 & 0.031 & 0.062 & 0.125 & 0.031 & 0.656 & 0.031 \\
EEG decoder, six paired sessions & 59.1 & 43.2 & 82.6 & 32.8 & 66.9 & 30.6 & 70.6 \\
\end{tabular}
\end{ruledtabular}
\end{table}

\emph{Controls for trivial sources of the decoding.} We checked that the accuracy does not come from the pipeline, from later trials or from the scalp. With training labels shuffled five times per fold, the same pipeline, including the selection of its settings, returned chance accuracy in every participant (\NIRxShuffledRange{}). The image shown next was decoded within three points of chance. These controls suggest that neither the pipeline itself nor the next image accounts for the accuracy. The eight short channels alone, which record mainly the scalp, also classified at chance (\NIRxShortOnlyRange{}).

\emph{Trial estimation.} Ridge regularisation raised accuracy over unregularised LSA in every participant above chance (Table~\ref{tabS:nirx_estimation}). The chosen relative penalty ranged over the whole grid, from 0.001 to 100, and was 0.1 or 1 in \NIRxRidgeMidPenaltyFolds{}. With the settings chosen for the current image, the preceding and the next image were decoded about as well as under unregularised LSA. When the settings were instead chosen to decode the next image, the selection preferred heavy penalties and a late response, and the next image was decoded well above chance in three participants. Strong regularisation can therefore merge neighbouring trials, but the settings chosen for the current image did not.

\begin{table}[tp]
\renewcommand{\baselinestretch}{1}\small
\caption{\label{tabS:nirx_estimation}\textbf{Low-density trial estimation and its controls.} Ten-class accuracy (\%) over each participant's six held-out sessions (columns, subject number); chance is 10\% for the current, preceding and next image. Ridge settings were chosen per fold on the validation session (Section~\ref{secS:fnirs}); the preceding- and next-image rows use the same choice unless stated. Preceding-image rows exclude each session's first trial and next-image rows its last.}
\footnotesize\renewcommand{\arraystretch}{0.9}\setlength{\tabcolsep}{2.5pt}
\begin{ruledtabular}
\begin{tabular}{lccccccc}
Analysis & 01 & 03 & 04 & 05 & 06 & 07 & 08 \\
\hline
\emph{Ridge-regularised LSA (primary)} & & & & & & & \\
\quad current image & 32.7 & 23.7 & 40.9 & 10.5 & 34.7 & 12.6 & 17.7 \\
\quad preceding image & 11.8 & 10.8 & 14.4 & 10.0 & 15.7 & 9.1 & 11.6 \\
\quad next image & 10.7 & 12.2 & 11.1 & 11.6 & 10.7 & 10.3 & 10.2 \\
\quad current image, training labels shuffled & 10.0 & 10.1 & 11.0 & 9.7 & 9.9 & 10.1 & 10.2 \\
\quad next image, settings chosen for it & 16.9 & 13.7 & 24.4 & 10.5 & 21.7 & 10.4 & 11.0 \\
\quad current image, nearest short channel regressed & 28.7 & 24.5 & 40.6 & 12.5 & 34.5 & 11.3 & 17.5 \\
\quad current image, mean short channel regressed & 31.8 & 24.0 & 40.4 & 11.7 & 34.0 & 12.1 & 19.1 \\
\emph{Unregularised LSA} & & & & & & & \\
\quad current image & 29.2 & 21.3 & 25.3 & 10.9 & 27.2 & 11.6 & 15.2 \\
\quad preceding image & 11.5 & 9.8 & 13.5 & 9.0 & 16.3 & 10.5 & 10.0 \\
\quad next image & 9.9 & 11.5 & 9.5 & 9.3 & 10.5 & 10.4 & 10.8 \\
\emph{Channel sets, unregularised LSA} & & & & & & & \\
\quad short channels only & 8.8 & 9.3 & 10.4 & 10.3 & 9.3 & 9.7 & 8.8 \\
\quad long and short channels & 28.4 & 20.6 & 23.6 & 11.1 & 24.7 & 11.1 & 14.5 \\
\quad long, mean short channel regressed & 28.8 & 21.6 & 25.7 & 11.7 & 26.7 & 10.8 & 16.4 \\
\quad long, nearest short channel regressed & 24.9 & 22.4 & 25.1 & 9.8 & 24.4 & 8.9 & 14.9 \\
\emph{Channel sets, flat $[0,8]$ s window} & & & & & & & \\
\quad long channels & 26.8 & 19.4 & 27.8 & 9.3 & 29.1 & 11.3 & 14.1 \\
\quad short channels only & 9.9 & 10.0 & 10.6 & 10.2 & 9.3 & 10.4 & 10.5 \\
\quad long and short channels & 20.8 & 18.0 & 23.8 & 8.8 & 25.7 & 11.9 & 12.1 \\
\quad long, mean short channel regressed & 24.0 & 19.2 & 26.1 & 9.9 & 27.1 & 11.3 & 13.7 \\
\quad long, nearest short channel regressed & 22.1 & 18.1 & 27.8 & 9.7 & 27.8 & 11.1 & 15.0 \\
\quad short channels only, preceding image, $[0,4]$ s & 10.7 & 11.3 & 10.2 & 10.2 & 10.5 & 10.1 & 10.6 \\
\emph{Chromophores} & & & & & & & \\
\quad HbO only, unregularised LSA & 19.7 & 19.4 & 23.8 & 11.7 & 23.4 & 11.8 & 15.9 \\
\quad HbR only, unregularised LSA & 27.5 & 20.8 & 22.7 & 11.5 & 25.1 & 11.4 & 11.8 \\
\quad HbO only, flat $[0,8]$ s & 19.6 & 18.8 & 24.9 & 9.4 & 27.8 & 12.1 & 15.2 \\
\quad HbR only, flat $[0,8]$ s & 27.2 & 20.6 & 25.6 & 9.7 & 28.7 & 11.4 & 13.7 \\
\end{tabular}
\end{ruledtabular}
\end{table}

\emph{Short-channel regression.} To test whether scalp haemodynamics carry the decoding, we recomputed the primary estimate on long channels after regressing out the short channel at the same source, or the mean short channel. The selection of the ridge settings was repeated in every fold (Table~\ref{tabS:nirx_estimation}). With the nearest short channel, accuracy changed by at most \NIRxRidgeNearestShortOthersMaxAbsPP{} points in the five other participants above chance and fell by \NIRxRidgeNearestShortSubjectOnePP{} points in subject-01, where it fell in all six held-out sessions. With the mean short channel, it changed by less than 1.5 points in every participant. Most of the decoding therefore does not depend on signals shared with the short channels, although part of it may in subject-01.

The other representations gave the same result. Short channels alone classified at chance on each, and regressing out the mean short-channel signal left long-channel accuracy almost unchanged. Regressing out the short channel at the same source again lowered accuracy most in subject-01, by about as much as on the primary estimate. Short channels did not decode the preceding image in the $[0,4]$ s window.

\begin{figure}[tbp]
\centering
\includegraphics{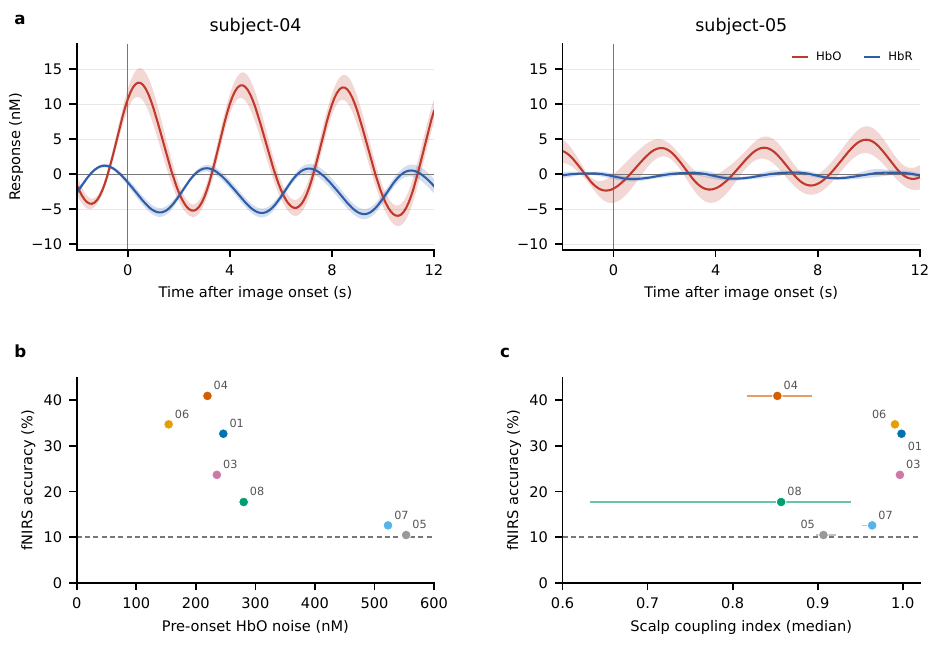}
\caption{\label{figS:optical}\textbf{The measured low-density optical signal.} \textbf{a,} Mean HbO and HbR response to image onset of subject-04, the most accurate participant, and of subject-05, the one that did not pass the chance test, averaged over the 22 long channels and referenced to the 2 s before onset (mean and standard error over six sessions). \textbf{b,} Pre-onset HbO noise against fNIRS accuracy for the seven participants. \textbf{c,} Median scalp coupling index of the long channels against fNIRS accuracy; lines span the six session medians. The class-specific amplitude of all seven participants is in main Fig.~4d. Concentrations come from the modified Beer--Lambert law with the assumptions of Section~\ref{secS:fnirs}; dashed lines in b and c denote 10\% chance.}
\end{figure}

\emph{Timing and carry-over.} At any moment the fNIRS signal mixes the current image with the one before it. In the first 2 s after onset, the preceding image was decoded better than the current one in every participant. Information about the current image appeared from 2 s in four of the five most accurate participants. It was largest 4 to 8 s after onset in four of them, and similar from 2 to 8 s in subject-03 (main Fig.~4c). A classifier trained on the $[0,4]$ s window therefore predicted the preceding image better than the one being viewed in every participant (Fig.~\ref{figS:timing_background}b). The GLM removed most of this carry-over: preceding-image accuracy fell to within six points of chance in every participant (Table~\ref{tabS:nirx_controls}).

\begin{figure}[tbp]
\centering
\includegraphics{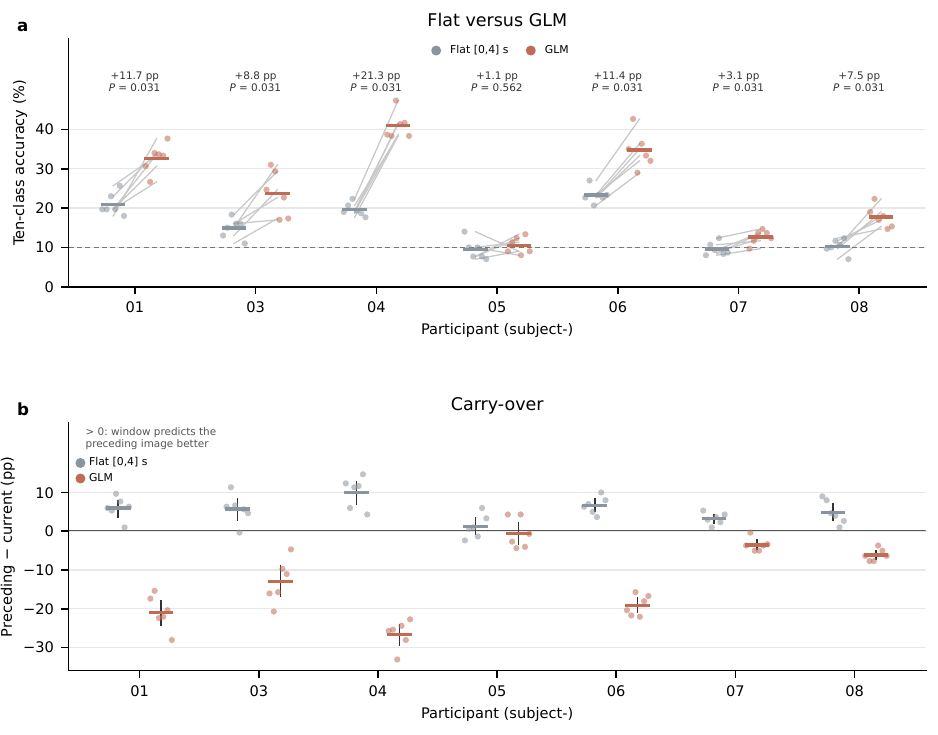}
\caption{\label{figS:timing_background}\textbf{Low-density fNIRS: flat window against the GLM, and carry-over.}
\textbf{a,} Ten-class accuracy with the fixed $[0,4]$ s window and with the GLM. Points are the six held-out sessions, joined across the two, and the annotation gives the GLM$-$flat difference with its exact sign-flip $P$.
\textbf{b,} Preceding-minus-current accuracy for the flat $[0,4]$ s window (grey) and the GLM (orange); positive values mean that the preceding image is predicted better. Bars are bootstrap 95\% confidence intervals over the six sessions.
The dashed line in a denotes 10\% chance.}
\end{figure}

\emph{Measured signal.}\label{secS:optical} The mean response to image onset repeated every 4 s, because an image appeared every 4 s, and in subject-04 HbR moved opposite to HbO (Fig.~\ref{figS:optical}a). The class-specific amplitude, i.e. the spread of the ten class means, rose in subject-04's HbO above the 95th percentile of its permutation floor between about 3 and 9 s after onset; in subject-05 it stayed below (main Fig.~4d). Averaged over 4 to 8 s, the HbR amplitude exceeded all 200 permutations in subject-01, subject-03, subject-04 and subject-06, and the HbO amplitude in subject-04 and subject-06. In subject-05, subject-07 and subject-08, both chromophores stayed below the 95th percentile of the permutations. HbO and HbR alone each classified subject-01, subject-03, subject-04 and subject-06 above chance (Table~\ref{tabS:nirx_estimation}).

\emph{Representation and timing.} Ridge LSA (the GLM) was more accurate than the flat $[0,4]$ s window in all six held-out sessions of every participant but subject-05 (Fig.~\ref{figS:timing_background}a; Table~\ref{tabS:nirx_controls}). Part of this advantage is timing, because the window ends before the response has peaked. Flat-window accuracy rose with window length. In subject-08, the $[0,4]$ s window was at chance, whereas the 8 s window reached \NIRxWindowEightSubjectEight{}. Regularisation gave the rest. Ridge LSA exceeded even the 8 s window in every participant, by up to \NIRxLSAWindowEightMaxAbsPP{} percentage points. Unregularised LSA was only about as accurate as that window (differences of at most \NIRxUnregLSAWindowEightMaxAbsPP{} points in either direction). Subject-05 and subject-07 stayed within four points of chance in every fNIRS row of the table.

\emph{Participants near chance.} The two participants near chance had noisier signals than the others, but not poorer contact with the scalp. Before onset, the signals of subject-05 and subject-07 fluctuated most, in HbO (\NIRxNoiseNearChance{}, against \NIRxNoiseOthersRange{}; Fig.~\ref{figS:optical}b) and in HbR. Their scalp coupling index was within the range of the other participants (\NIRxCouplingNearChance{}, against \NIRxCouplingOthersRange{}; Fig.~\ref{figS:optical}c).

\emph{Channel occlusion.} For the maps of main Fig.~5a, each fold's classifier was refitted with its chosen settings, which reproduced the saved accuracy of every held-out session. The HbO and HbR estimates of one long channel were then set to their training means in the held-out session, i.e. to zero after standardisation. The loss of accuracy, averaged over the six folds, is the value of the map. Reproducibility is the correlation over the 22 channels between the mean map of the odd folds and that of the even folds. The similarity of two participants was computed from these halves as for the EEG maps (Section~\ref{secS:eeg_results}), and their transfer accuracy is the mean of the two directions in main Fig.~5c.

We tested the association between the two by permuting the participants of the similarity matrix 10,000 times (one-sided). To remove each participant's overall level, we subtracted from every pair, in both matrices, the least-squares sum of one value per participant. The relation of main Fig.~5d held after this subtraction ($r=\NIRxMapTransferLevelsR{}$, $P\NIRxMapTransferLevelsP{}$). We also looked at the five most accurate participants alone, a subset chosen after the results were seen. There the relation was present before the subtraction but not distinguishable from zero after it ($P\NIRxMapTransferTopFiveLevelsP{}$). Ten pairs are too few to settle whether it holds within this group.

The maps describe what each classifier relied on. They do not locate the response on the cortex, because the montage was not registered to individual anatomy and the classifier weighs channels jointly.

\emph{Transfer between participants.} For each of the six folds, the classifier of one participant was tested on the held-out session of every other participant, with that fold's choice of ridge penalty, response delay and SVM $C$ (main Fig.~5c). All participants saw the same image sequence in a given session, so the classifier had never been trained on the sequence of its test session. The pooled classifier was trained on the training sessions of the six other participants together, and the three settings were chosen on their validation sessions. Features were scaled with the training means and standard deviations, as in the primary analysis. Standardising each session's features over its own trials beforehand gave similar accuracies (source data). The pairwise classifiers averaged \NIRxCrossPairMean{} and the pooled classifiers reached \NIRxCrossPooledTopRange{} in the five most accurate participants.

\begin{figure}[tbp]
\centering
\includegraphics{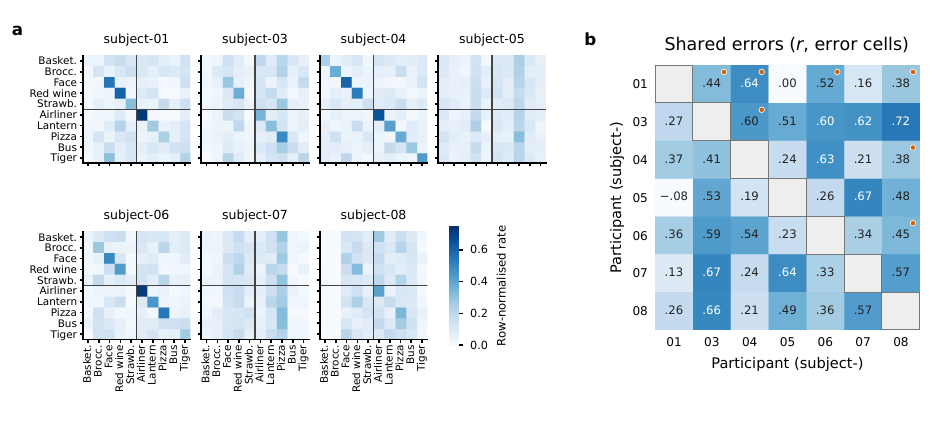}
\caption{\label{figS:nirx_confusion}\textbf{Low-density confusion matrices and shared errors.} \textbf{a,} Row-normalised out-of-fold confusion matrices of the GLM estimate (ridge-regularised LSA), pooled over the six held-out sessions (rows, true class; columns, predicted class); lines separate the five white-background classes, listed first, from the five non-white classes. Class names are shortened: Basket., basketball; Brocc., broccoli; Strawb., strawberry; Lantern, jack-o'-lantern; Bus, school bus. \textbf{b,} Upper triangle, Pearson correlation between two participants' confusion matrices over the 90 off-diagonal (error) cells, for all 21 pairs; lower triangle, the mean of a null that keeps each participant's prediction biases. A dot marks the pairs that exceeded this null (one-sided $P<0.05$, uncorrected).}
\end{figure}

Fig.~\ref{figS:nirx_confusion} shows the confusion matrices of the seven participants and the correlations between their errors.

\emph{Shared errors.}\label{secS:shared} Some pairs of participants made the same errors, beyond what their individual prediction biases explain. To show this, we had to exclude two simpler reasons for similar confusion matrices. First, any two above-chance classifiers correlate over all 100 cells because both have heavy diagonals (Fig.~\ref{figS:nirx_confusion}a), so we compared only the 90 off-diagonal error cells. Second, two classifiers that favour the same guesses would also correlate. We therefore compared each pair with a null that keeps each participant's prediction biases but otherwise draws the two participants' errors independently (Fig.~\ref{figS:nirx_confusion}b).

Seven of the 21 pairs exceeded this null (one-sided $P\le\NIRxBiasNullExceedMaxP{}$, uncorrected; four after Bonferroni correction for 21 pairs), and all seven were among the ten pairs formed by the five most accurate participants. No pair that included subject-05 or subject-07 exceeded it, although some had high correlations, which their shared prediction biases explain.

\emph{Interpretation limits.} Shared errors can be seen only where decoding works, because a classifier near chance mostly reproduces its prediction biases. Subject-05 and subject-07, for example, both most often predicted pizza. The pairs are not independent, since each participant belongs to six of them. All participants also saw the same six image sequences, so effects of the sequence could be shared. Accuracy was also uneven across classes: basketball was recognised in at most 4\% of its trials in five of the six participants above chance. The correlation between error cells therefore describes working classifiers and does not, on its own, show that two participants encode a stimulus in the same way.

\emph{Image background.}\label{secS:background} Five classes were shown on a white background and five were not (Fig.~\ref{figS:stimulus_examples}), so the two groups differ in luminance. To see how much of the fNIRS decoding rests on this difference, we trained the primary classifier on only two labels, white background and the rest. Trial estimates, folds and settings were those of the ten-class analysis. Accuracy was \NIRxBackgroundBinaryMean{} on average over the seven participants (chance 50\%). For comparison, we did the same for each of the other 125 ways of splitting the ten classes into two groups of five. Their accuracies averaged \NIRxBackgroundOtherSplitsMean{}, and the background split ranked \NIRxBackgroundRank{}th of the 126. The fNIRS estimates therefore separate the two background groups less well than a typical grouping of classes. This analysis was added after the others were complete.

\begin{figure}[tbp]
\centering
\includegraphics{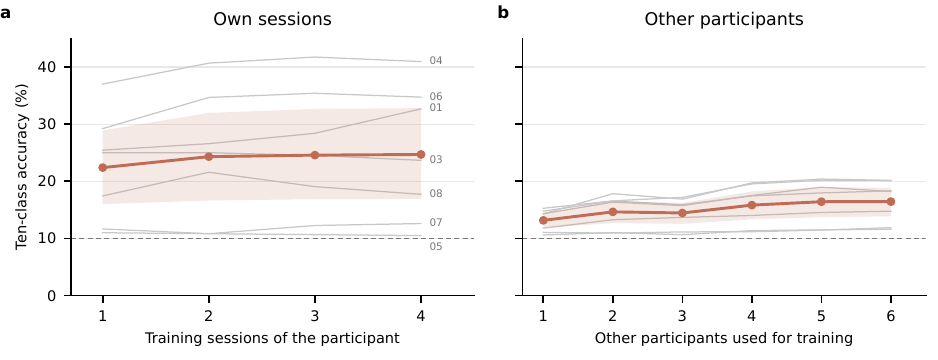}
\caption{\label{figS:nirx_learning}\textbf{Low-density fNIRS accuracy against the amount of training data.} \textbf{a,} Accuracy against the number of the participant's own training sessions. \textbf{b,} Accuracy on a held-out participant against the number of other participants used for training. Grey lines are participants, labelled by subject number in a; the coloured line is the mean over the seven participants with a participant-bootstrap 95\% confidence band. Dashed lines denote 10\% chance.}
\end{figure}

\emph{Learning curves.} Adding training data changed fNIRS accuracy little (Fig.~\ref{figS:nirx_learning}). The curves were built like the EEG ones (main Fig.~2b and Fig.~\ref{figS:learning}). Within participants, the first three to six sessions in cyclic folds gave one to four training sessions. Across participants, one to six other participants served for training (five fixed draws of which participants; one for six). Averaged over the seven participants, accuracy was \NIRxLearningWithinOne{} with one training session of the participant's own and \NIRxLearningWithinFour{} with four. With other participants it rose from \NIRxLearningCrossOne{} with one to \NIRxLearningCrossSix{} with six. Six other participants therefore gave less than one session of the participant's own, as in EEG.

\subsection{Decision-level fusion of the two modalities}\label{secS:fusion}

\begin{figure}[tbp]
\centering
\includegraphics{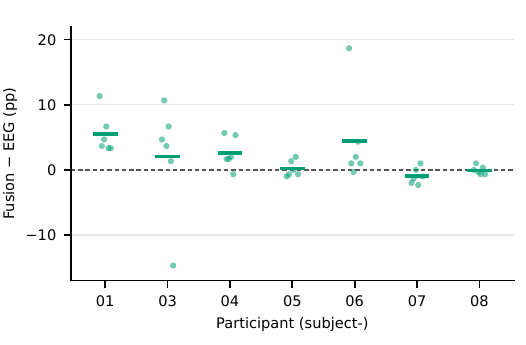}
\caption{\label{figS:fusion_gain}\textbf{Fusion gain in each held-out session.} Fusion-minus-EEG accuracy of the primary rule (EEG weight chosen on the validation session) for the seven low-density participants. Points are the six held-out sessions and bars their mean; the dashed line denotes no difference.}
\end{figure}

Table~\ref{tabS:nirx_fusion} gives the low-density fusion results of main Fig.~4a with bootstrap intervals and the change in negative log-likelihood. Fig.~\ref{figS:fusion_gain} shows the difference in every held-out session. Subject-01 gained in all six, one session carried most of subject-06's mean gain, and one session of subject-03 lost \NIRxFusionSubjectThreeWorstSessionPP{} points. The negative log-likelihood of the true class grows when predictions are confidently wrong. Fusion raised it in six of the seven participants, most in subject-04 and subject-08. By this measure, the fused probabilities were therefore worse than those of EEG alone, even where accuracy rose. The mean gain of the five participants with the most accurate fNIRS, given in the main text, is that of a subset chosen after the results were seen.

\begin{table}[tbp]
\caption{\label{tabS:nirx_fusion}\textbf{Decision-level fusion in the low-density cohort.} Gains are fusion minus EEG-only accuracy over each participant's six held-out sessions, with percentile bootstrap intervals, which are descriptive with six sessions; $\Delta$ NLL is relative to EEG-only, so positive values are worse. The rule is defined in Section~\ref{secS:fusion_rules}. The EEG-only baselines (last row of Table~\ref{tabS:nirx_controls}) come from six-session EEG models, so for the participants of the architecture cohort the baseline lies below the twelve-session accuracy of main Fig.~2a.}
\begin{ruledtabular}
\begin{tabular}{lccccc}
Participant & Fused & Gain (pp) & 95\% CI (pp) & raw $P$ & $\Delta$ NLL \\
\hline
subject-01 & 64.6\% & $5.5$ & $[3.6,\ 7.9]$ & 0.03125 & $+0.009$ \\
subject-03 & 45.3\% & $2.1$ & $[-5.2,\ 7.3]$ & 0.5625 & $+0.020$ \\
subject-04 & 85.2\% & $2.6$ & $[0.9,\ 4.3]$ & 0.0625 & $+0.107$ \\
subject-05 & 33.0\% & $0.2$ & $[-0.7,\ 1.1]$ & 0.8125 & $+0.012$ \\
subject-06 & 71.4\% & $4.4$ & $[0.7,\ 10.4]$ & 0.0625 & $-0.002$ \\
subject-07 & 29.7\% & $-0.9$ & $[-1.8,\ 0.0]$ & 0.1875 & $+0.044$ \\
subject-08 & 70.5\% & $-0.1$ & $[-0.5,\ 0.4]$ & 1 & $+0.214$ \\
\end{tabular}
\end{ruledtabular}
\end{table}

\subsection{Several test trials read out together}\label{secS:pooling}

All accuracies above are for single trials. A design that shows several images of one class before each decision could combine their trials, so we asked what accuracy that would give. The classifiers were those of the single-trial analyses and were not retrained. In each held-out session, the 30 test trials of a class were split at random into groups of $n$ trials. The logarithms of the class probabilities were averaged over the trials of a group, and the class with the largest mean was taken. Accuracies are means over 100 random groupings and the six held-out sessions of a participant. With one trial per group, they equal the single-trial accuracies.

With ten trials, which take 40 s to record, fNIRS accuracy rose from \NIRxPoolOneMean{} to \NIRxPoolTenMean{} on average over the seven participants (\NIRxPoolTenRange{}; main Fig.~4b), a gain in every participant (sign-flip test over the seven participants, $P=\NIRxPoolGainP{}$).

At the same number of trials, fNIRS stayed below EEG: it was less accurate on the paired sessions in every participant, with one trial ($P=\NIRxVersusEEGOneP{}$) and with ten. fNIRS with ten trials did not differ significantly from EEG with one ($P=\NIRxTenVersusEEGOneP{}$) and was the more accurate of the two in subject-01, subject-03, subject-04 and subject-06. For subject-05 and subject-07, whose single-trial fNIRS accuracy was near chance, it was at most \NIRxPoolNearChanceMax{} at every group size.

Averaging the fNIRS trial estimates of a group before classification, in place of the classifier outputs, gave almost the same accuracy with ten trials (\NIRxPoolTenAverageMean{}). The groups were formed with the class labels and the images within a group differed, so these values describe a design with repeated presentations of a class.

On the logarithmic axis of main Fig.~4b, the fNIRS curve is close to a straight line and the EEG curve flattens. Accuracy cannot exceed 100\%, and EEG started nearer this bound. Errors shared by the trials of one class in a session, which combining does not remove, would flatten the curve further.

\FloatBarrier
\end{document}